\documentclass[letterpaper,11pt]{article}

\usepackage[arXiv,nonanonym]{optional}

\usepackage{verbatim}

\usepackage[margin=1in]{geometry}
\usepackage{setspace}
\usepackage{graphicx}
\usepackage{epsfig}

\usepackage{microtype} %
\usepackage{array} %

\usepackage{amssymb}
\usepackage{amsmath}
\usepackage{amsthm}
\usepackage{mathtools} %
\usepackage{stmaryrd} %
\usepackage{stackrel} %
\usepackage{latexsym} %

\usepackage{tikz-cd}
\usetikzlibrary{tikzmark,positioning,calc}

\usepackage{algorithm}
\usepackage[noend]{algpseudocode}
\algnewcommand{\LineComment}[1]{\Statex\hspace{\algorithmicindent}\(\triangleright\) #1}
\algnewcommand\algorithmicforeach{\textbf{for each}}
\algdef{S}[FOR]{ForEach}[1]{\algorithmicforeach\ #1\ \algorithmicdo}
\usepackage{etoolbox} %

\usepackage{caption}
\usepackage{subcaption}

\usepackage{makecell} %
\usepackage{booktabs} %
\usepackage{multirow} %
\usepackage{tablefootnote} %

\usepackage[hidelinks]{hyperref} %
\usepackage[symbol]{footmisc}
\usepackage{makeidx} %
\usepackage{url} %
\usepackage{color}
\usepackage{xcolor}
\usepackage{xspace} %
\usepackage[normalem]{ulem} %
\usepackage{soul} %
\usepackage{ifpdf} %
\usepackage{extarrows}
\usepackage{stackengine}    
\usepackage{lipsum}
\usepackage{bm}
\usepackage{cleveref} %
\usepackage{cite} %

\usepackage{ifthen} %

\usepackage{aliascnt} %

\makeatletter
\expandafter\patchcmd\csname\string\algorithmic\endcsname{\itemsep\z@}{\itemsep=0.25ex}{}{}
\makeatother

\theoremstyle{plain}
    \newtheorem{theorem}{Theorem}

    \newaliascnt{proposition}{theorem}
    \newtheorem{proposition}[proposition]{Proposition}
    \aliascntresetthe{proposition}

    \newaliascnt{conjecture}{theorem}
    
    \aliascntresetthe{conjecture}

    \newaliascnt{lemma}{theorem}
    
    \aliascntresetthe{lemma}

    \newaliascnt{corollary}{theorem}
    
    \aliascntresetthe{corollary}

    \newaliascnt{fact}{theorem}
    \newtheorem{fact}[fact]{Fact}
    \aliascntresetthe{fact}

    \newaliascnt{observation}{theorem}
    \newtheorem{observation}[observation]{Observation}
    \aliascntresetthe{observation}

\theoremstyle{definition}
    \newaliascnt{definition}{theorem}
    \newtheorem{definition}[definition]{Definition}
    \aliascntresetthe{definition}

    \newtheorem{problem}{Problem}

    \newaliascnt{remark}{theorem}
    \newtheorem{remark}[remark]{Remark}
    \aliascntresetthe{remark}

    \newtheorem*{remark*}{Remark}
    \newtheorem*{example*}{Example}

\usepackage{enumitem}
\setlist[itemize]{leftmargin=\parindent}
\setlist[enumerate]{leftmargin=\parindent}
\setlist[description]{font=\bfseries,leftmargin=\parindent}

\title{Computing Optimal Persistent Volumes: Algorithms via Search and NP-hardness in General}

\opt{nonanonym}{\author{Tao Hou\thanks{Department of Computer Science, University of Oregon, Eugene, OR, USA. \texttt{taohou@uoregon.edu}}
\and Amir Nayyeri\thanks{School of Electrical Engineering and Computer Science, Oregon State University, OR, USA. \texttt{Amir.Nayyeri@oregonstate.edu}}
\and Yiyang Zhang\thanks{Department of Computer Science, University of Oregon, Eugene, OR, USA. \texttt{yiyz@uoregon.edu}}
}}

\date{}

\crefname{observation}{Observation}{Observations}
\Crefname{observation}{Observation}{Observations}

\newcommand{\para}[1]{\opt{arXiv}{\paragraph{#1}}\opt{SoCG}{\subparagraph*{#1}}}

\newcommand{\Hm}{\mathsf{H}}

\newcommand{\Chn}{\mathsf{C}}
\newcommand{\Zyc}{\mathsf{Z}}
\newcommand{\Bnd}{\mathsf{B}}
\newcommand{\del}{\partial}

\newcommand{\Real}{\mathbb{R}}

\newcommand{\by}{\times}

\renewcommand{\ker}{\mathrm{ker}}

\newcommand{\img}{\mathrm{img}}

\newcommand{\Pers}{\mathsf{Pers}}

\newcommand{\sspn}{\mathcal{S}}
\renewcommand{\bar}[1]{\overline{#1}}

\newcommand{\lbarrowspace}{\;}

\newcommand{\incto}{\hookrightarrow}
\newcommand{\inctosp}[1]{\xhookrightarrow{\lbarrowspace#1\lbarrowspace}}

\newcommand{\Set}[1]{\{#1\}}

\newcommand{\cancelText}[1]{}

\let\emptyset\varnothing

\let\intsec\intersect
\let\union\cup

\newcommand{\Fcal}{\mathcal{F}}

\newcommand{\Ical}{\mathcal{I}}

\newcommand{\Zbb}{\mathbb{Z}}

\newcommand{\aG}{\alpha}

\newcommand{\iG}{\iota}
\newcommand{\kG}{\kappa}

\newcommand{\oG}{\omega}

\newcommand{\sG}{\sigma}

\newcommand{\tG}{\tau}

\newcommand{\zG}{\zeta}

\newcommand{\dm}{p}
\newcommand{\dmx}{q}
\newcommand{\bi}{b}
\newcommand{\di}{d}
\newcommand{\fcnt}{m}
\newcommand{\scnt}[1]{\ifthenelse{\equal{#1}{}}{n}{n_{#1}}}

\newcommand{\sx}{\sG}
\newcommand{\sxb}{\tG}
\newcommand{\ft}{\Fcal}
\newcommand{\cx}{K}
\newcommand{\acx}{X} %
\newcommand{\tcx}{\mathbb{K}} %
\newcommand{\tb}{T} %
\newcommand{\fsx}[1]{\sG_{#1}}
\newcommand{\sfsx}{\hat{\sG}}
\newcommand{\cyc}{z}
\newcommand{\chn}{A}
\newcommand{\chnx}{B}
\newcommand{\rchn}{A}
\newcommand{\ochn}{A^*} %
\newcommand{\pair}[3][]{\ifthenelse{\equal{#1}{}}{(\fsx{#2},\fsx{#3})}{(#1_{#2},#1_{#3})}}
\newcommand{\mat}{M}
\newcommand{\wt}{w}
\newcommand{\asx}{\sigma} %
\newcommand{\asxy}{\tau} %
\newcommand{\Q}{Q} %
\newcommand{\visited}{P} %
\newcommand{\cs}[1]{|{#1}|} %
\renewcommand{\ss}{\kG} %
\newcommand{\cfd}{c} %
\newcommand{\chna}{A} %
\newcommand{\chnb}{\bar{A}} %
\newcommand{\pv}{V} %
\newcommand{\opv}{V^*} %

\ExplSyntaxOn
\NewExpandableDocumentCommand{\OPC}{m}
 {
   \tl_if_blank:nTF {#1}
     {OPC}
     {OPC\textsubscript{${#1}$}}
 }
\ExplSyntaxOff

\ExplSyntaxOn
\NewExpandableDocumentCommand{\OPBC}{m}
 {
   \tl_if_blank:nTF {#1}
     {OPBC}
     {OPBC\textsubscript{${#1}$}}
 }
\ExplSyntaxOff

\makeatletter
\newcommand*{\da@rightarrow}{\mathchar"0\hexnumber@\symAMSa 4B }
\newcommand*{\da@leftarrow}{\mathchar"0\hexnumber@\symAMSa 4C }
\newcommand*{\xdashrightarrow}[2][]{%
  \mathrel{%
    \mathpalette{\da@xarrow{#1}{#2}{}\da@rightarrow{\;}{}}{}%
  }%
}
\newcommand{\xdashleftarrow}[2][]{%
  \mathrel{%
    \mathpalette{\da@xarrow{#1}{#2}\da@leftarrow{}{}{\;}}{}%
  }%
}
\newcommand{\xdashleftrightarrow}[2][]{%
  \mathrel{%
    \mathpalette{\da@xarrow{#1}{#2}\da@leftarrow\da@rightarrow{}{}}{}%
  }%
}
\newcommand*{\da@xarrow}[7]{%
  \sbox0{$\ifx#7\scriptstyle\scriptscriptstyle\else\scriptstyle\fi#5#1#6\m@th$}%
  \sbox2{$\ifx#7\scriptstyle\scriptscriptstyle\else\scriptstyle\fi#5#2#6\m@th$}%
  \sbox4{$#7\dabar@\m@th$}%
  \dimen@=\wd0 %
  \ifdim\wd2 >\dimen@
    \dimen@=\wd2 %
  \fi
  \count@=2 %
  \def\da@bars{\dabar@\dabar@}%
  \@whiledim\count@\wd4<\dimen@\do{%
    \advance\count@\@ne
    \expandafter\def\expandafter\da@bars\expandafter{%
      \da@bars
      \dabar@ 
    }%
  }%
  \mathrel{#3}%
  \mathrel{%
    \mathop{\da@bars}\limits
    \ifx\\#1\\%
    \else
      _{\copy0}%
    \fi
    \ifx\\#2\\%
    \else
      ^{\copy2}%
    \fi
  }%
  \mathrel{#4}%
  \!\!
}
\makeatother

\newcounter{desccounter}

\usepackage{nicematrix}

\begin{document}

\date{}

\maketitle
\opt{arXiv}{\thispagestyle{empty}}

\begin{abstract}
Persistence representatives, especially the optimal ones, have been important augmentations to
the persistence barcodes.
Traditionally,
one often computes optimal \emph{cycle representatives} for persistence,
also called \emph{persistent cycles},
which represent the homology classes born and dying with the bars.
In this paper, we study 
the computational complexity of 
another 
type of optimal persistence representatives, 
the optimal \emph{persistent volumes}.
Persistent volumes have been considered in a linear-program-based 
software (Obayashi, 2018), which is frequently used for computing persistence representatives
of good quality in practice.
For a $p$-dimensional bar,
a persistent $(p+1)$-volume is
a $(p+1)$-chain
formed by the death time
that kills the homology class,
whose boundary gives a 
persistent $p$-cycle.
Taking the killing chain not only reveals
what happens at the birth of the feature,
but also provides insight
into how the feature dies from the formation of the killing chain.
We first show that computing optimal persistent $p$-volumes
is NP-hard for $p\geq 2$.
We then propose two algorithmic results: (1) a near-linear-time
algorithm for computing optimal persistent $p$-volumes
for $p$-manifolds,
and (2) a fixed-parameter tractable (FPT) algorithm 
for arbitrary filtrations parameterized by
the solution size and the maximum coface degree.
\end{abstract}

\opt{arXiv}{\newpage
\setcounter{page}{1}}

\section{Introduction}

In persistent homology,
the \emph{persistence barcode} (also called \emph{persistence diagram}) computed from
a filtered topological space
is an effective quantitative summary of the homological features in the data.
While the barcode identifies the durations (lifetimes) of 
homological features, 
the underlying geometry (shape) of these features 
is not fully captured by the barcode alone.
\emph{Persistence representatives} add the missing information by locating the specific features in the topological spaces as they are born and die,
allowing one to navigate back to the input spaces from the  bars (intervals).
For a bar, 
some arbitrarily chosen representatives may exhibit arbitrary shapes
and hence may not provide useful
descriptions of the features.
To provide a quality guarantee,
one usually  computes
\emph{optimal} representatives minimizing some appropriately chosen weights,
which provide more concise and localized descriptions of 
the features compared to the arbitrary choices.
The properties of optimal representatives 
can be critical for downstream analysis and interpretation~\cite{wu2017optimal,strommen2023topological,minamitani2022topological}.
In this paper,
we consider the weight of a chain as 
the sum of weights of its simplices.
Such weights for chains
are the most commonly adopted in related  homology localization problems~\cite{dey2019persistent,dey2020computing,chambers2009minimum,chen2011hardness,borradaile2020minimum,blaser2024parameterized,obayashi2018volume,li2021minimal,wu2017optimal}.
See references~\cite{chen2010measuring,dhar2024geometric,cohen2022lexicographic,DBLP:conf/compgeom/ChambersPS22,df35b0ed59aa43b39fa24c39d77f73b6}
for other weighting schemes adopted
in the literature.

\begin{figure}[!tb]
  \centering
  \includegraphics[width=\linewidth]{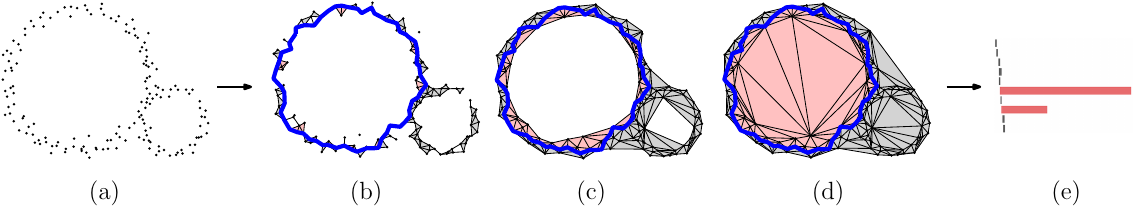}
  \caption{A point cloud in (a), with its $\alpha$-filtration in (b--d) and the 1st persistence barcode in (e).
  The blue cycle is a persistent 1-cycle for the longest bar, 
  which is born in (b) and dies when the hole is filled in (d).
  The pink triangles constitute a persistent 2-volume 
  (also a persistent bounded 2-chain)
  formed at the death of the bar,
  whose boundary is the blue persistent 1-cycle.}
  \label{fig:doublering}
\end{figure}

The representatives typically used in persistent homology are \emph{cycle representatives},
also called \emph{persistent cycles},
which are cycles that represent the homology classes born and dying with the bars.
See \Cref{fig:doublering} for an example, where the blue persistent 1-cycle represents the longest
bar in the barcode.
Several studies~\cite{dey2019persistent,dey2020computing,wu2017optimal,li2021minimal}
have examined the computation of optimal persistent cycles
(or ones with good quality)
using the sum of simplex weights as the weighting scheme.
For example, 
the works~\cite{dey2019persistent,dey2020computing} show that
the problem is NP-hard in general,
while  optimal persistent $\dm$-cycles for $(\dm+1)$-manifolds
can be computed in polynomial time.

There are also works~\cite{obayashi2018volume,li2021minimal} that use
relaxations of integer programs for computing the representatives,
with the produced representatives often
found to be of reasonably good quality.
Interestingly, the objective functions considered in these two works are different.  
The integer program by the authors in~\cite{li2021minimal} targets optimal persistent cycles.
However,
the integer program 
by Obayashi~\cite{obayashi2018volume}
seeks to optimize the weight of a \emph{persistent volume}.
For a $\dm$-dimensional bar,
a {persistent $(\dm+1)$-volume} is a 
$(\dm+1)$-chain
formed by the death time 
that kills the homology class,
whose boundary gives a 
persistent $\dm$-cycle.
See \Cref{fig:doublering} for an example of a 
persistent $2$-volume (pink chain), whose boundary
is the blue persistent 1-cycle.
The advantage of taking the killing $(\dm+1)$-chain 
is apparent: not only do we
know what happens at the birth of the feature
by examining the boundary cycle,
but we also obtain the insight
into how the feature dies from the formation of the killing chain.

For a $\dm$-dimensional bar, 
computing optimal persistent $\dm$-cycles and 
computing optimal persistent $(\dm+1)$-volumes
are two different problems.
The work~\cite{obayashi2018volume} has provided some evidence
for this, and we provide some additional details in \Cref{sec:pbc-vs-pcyc}.
Despite the broad use of the software~\cite{obayashi2018volume},
compared to the
optimal persistent cycle problem,
the complexity of the optimal
persistent volume problem has received less study
under the weighting scheme of sum of simplex weights.
To the best of our knowledge,
the only polynomial-time algorithm
with theoretical guarantee
for the problem
is for the special case of
computing optimal persistent $\dm$-volumes
for  $\Real^\dm$-embedded complexes~\cite{schweinhart2015statistical,obayashi2018volume,lenzen2025persistent}.
Moreover, no hardness results or algorithms are known even for 
general inputs.

In this paper, 
we present the following results regarding 
the computational complexity
of the optimal persistent volume problem.
\begin{enumerate}
\item We show that computing optimal persistent  $\dm$-volumes is 
NP-hard for $\dm\geq 2$ (\Cref{sec:pbc-hard}),
while optimal persistent 1-volumes can be computed
by utilizing shortest-path algorithms (\Cref{sec:alg-dim-one}).
    \item We propose an algorithm for 
computing  optimal persistent  $\dm$-volumes for 
a filtration of a $\dm$-manifold, with or without boundary.
Note that persistent  $\dm$-volumes correspond to features 
in codimension 1 in a $\dm$-manifold.
The algorithm runs in $O(\scnt{})$ or $O(\scnt{}\log \scnt{})$ time,
depending on how simplices in the input are represented.
See \Cref{sec:mnfld} for details.
\item 
We propose a fixed-parameter tractable (FPT) algorithm 
for computing 
optimal persistent  $\dm$-volumes
for arbitrary filtrations
and arbitrary $\dm$.
The algorithm runs in
$O((\cfd-1)^\ss\mathrm{poly}(\scnt{}))$ time,
where $\scnt{}$ is  the input size,
$\ss$ is  the solution size,
and $\cfd$ is the  maximum coface degree.
The solution size is  the 
number of simplices in an optimal persistent 
$\dm$-volume,
and the 
maximum coface degree is the maximum number of $\dm$-cofaces of any $(\dm-1)$-simplex.
See \Cref{sec:fpt}.
\end{enumerate}

To obtain our results, we take a slightly 
different formulation of persistent volumes, called
\emph{persistent bounded chains}~\cite{df35b0ed59aa43b39fa24c39d77f73b6}
(see \Cref{dfn:pbc}).
For a $\dm$-dimensional bar, a persistent $(\dm+1)$-volume (\Cref{dfn:pv})
contains $(\dm+1)$-simplices inserted after the birth 
and before the death,
while 
a persistent bounded $(\dm+1)$-chain
can contain $(\dm+1)$-simplices inserted before the birth.
Removing one condition from
the definition simplifies our algorithm design
and the NP-hardness proof.
We show in \Cref{sec:pbc-properties}
that the two optimization problems 
(computing optimal persistent volumes and 
computing optimal persistent bounded chains)
are  equivalent (\Cref{prop:pv-pbc-same}).

We note that 
the thesis~\cite{df35b0ed59aa43b39fa24c39d77f73b6}
provides NP-hardness results and polynomial-time special cases
for computing the optimal persistent bounded chains
using the \emph{total persistence} as weights for the chains.
For a chain $\chn$ from a filtration $\ft$, 
let $\ft_\chn$ be the filtration obtained
by taking the intersection of each complex of $\ft$
with the closure of $\chn$.
The total persistence of $\chn$ in degree $\dmx$
is the sum 
of the lengths of all bars in the $\dmx$-th barcode of $\ft_\chn$.
As shown in~\cite{df35b0ed59aa43b39fa24c39d77f73b6},
the total persistence of $\chn$ in degree $\dmx$
is also equal to the sum of $\dmx$-th betti numbers
of complexes in $\ft_\chn$.
Such a weighting scheme, which measures the \emph{topological cost}
as indicated
by the author~\cite{df35b0ed59aa43b39fa24c39d77f73b6}, 
is therefore 
different from the geometric cost 
considered in this paper.

\section{Preliminaries}\label{sec:prelim}

\para{Homology.}
We briefly review conventions and notation adopted in this paper for simplicial homology. 
We refer to standard textbooks~\cite{hatcher2002algebraic,munkres2018elements} for a detailed treatment of homology theory.
For a simplicial complex $K$ and $p\geq 0$,
$\Chn_p(K)$, $\Zyc_p(K)$, $\Bnd_p(K)$, and $\Hm_p(K)$
denote the $p$-th chain group, cycle group, boundary group, and homology group of $K$, respectively.
We take coefficients in $\Zbb_2$ so that each $p$-chain 
can be considered as a set of $p$-simplices.
Note that this choice of coefficients is common in computational topology
and especially in homology localization problems~\cite{dey2019persistent,dey2020computing,chambers2009minimum,chen2011hardness,borradaile2020minimum,blaser2024parameterized}.

\para{Persistent homology.}
We briefly review concepts in persistent homology and refer to the 
textbooks~\cite{edelsbrunner2010computational,DW22}
for a detailed treatment.
A \emph{filtration} $\ft$ of a simplicial complex $\cx$ is
a nested sequence of subcomplexes of $\cx$,
\begin{equation}\label{eqn:prelim-ft}
\ft: \cx_0 \subseteq \cx_1 \subseteq \cdots \subseteq \cx_\fcnt=\cx.
\end{equation}
Applying the $\dm$-th homology to each $\cx_i$ in $\ft$, we obtain a $\dm$-th
\emph{persistence module}, 
\[\Hm_\dm(\ft): \Hm_\dm(\cx_0) \to \Hm_\dm(\cx_1) \to \cdots \to \Hm_\dm(\cx_\fcnt),\]
where each map is induced by inclusion.
The module $\Hm_\dm(\ft)$ admits an \emph{interval decomposition}
of the form $\Hm_\dm(\ft)\simeq\bigoplus_{i=1,\ldots,\ell}\Ical^{[b_i,d_i)}$.
Each $\Ical^{[b_i,d_i)}$ is a special type of persistence module,
called an \emph{interval module},
supported over the interval $[b_i,d_i)$.
The \emph{$\dm$-th persistence barcode} of $\ft$, denoted $\Pers_\dm(\ft)$,
is the collection of intervals $\Pers_\dm(\ft):=\{[b_i,d_i)\mid i=1,\ldots,\ell\}$.
Each $[b_i,d_i)\in\Pers_\dm(\ft)$ is either a \emph{finite} interval, 
where $0\leq b_i<d_i\leq\fcnt$,
or an \emph{infinite} interval, 
where $0\leq b_i\leq\fcnt$ and $d_i=\infty$.

In this paper, we often
assume a filtration $\ft$ as in \eqref{eqn:prelim-ft} to be \emph{simplex-wise},
meaning that $\cx_0=\emptyset$
and from each $\cx_{i-1}$ to $\cx_{i}$ a single simplex is inserted.
The filtration can then be written as follows,
\begin{equation}\label{eqn:prelim-sw-ft}
    \ft:\cx_0\inctosp{\fsx{1}}\cx_1\inctosp{\fsx{2}}\cdots\inctosp{\fsx{\fcnt}}\cx_\fcnt,
\end{equation}
where $\fsx{i}$ denotes the simplex inserted from $\cx_{i-1}$ to $\cx_{i}$.
Note that simplex-wise filtrations are commonly taken 
for computation and especially for finding optimal 
persistence representatives~\cite{obayashi2018volume,dey2020computing,dey2019persistent,wu2017optimal}.
For a simplex-wise $\ft$,
we take an alternative view of $\Pers_\dm(\ft)$.
Specifically,
we treat each finite interval $[\bi,\di)\in\Pers_\dm(\ft)$ 
as a \emph{pair}
$(\fsx{\bi},\fsx{\di})$,
also called a \emph{finite} pair,
where $\fsx{\bi}$ is a $\dm$-simplex and $\fsx{\di}$ is a $(\dm+1)$-simplex.
Moreover,
we treat each infinite interval $[\bi,\infty)\in\Pers_\dm(\ft)$ 
as a pair
$(\fsx{\bi},\infty)$,
also called an \emph{infinite} pair,
where $\fsx{\bi}$ is a $\dm$-simplex.
The first simplex (e.g., $\fsx{\bi}$) in a pair is called \emph{positive}
and the second simplex (e.g., $\fsx{\di}$) in a (finite) pair is called \emph{negative}.
When a positive $\dm$-simplex is inserted in $\ft$,
we have that new $\dm$-cycles appear and
the other cycle and boundary groups stay the same.
When a negative $\dm$-simplex is inserted in $\ft$,
new $(\dm-1)$-boundaries appear and
the other cycle and boundary groups stay the same.

We present the following fact regarding finite persistence pairs,
which is used in proofs throughout the paper.
The proof of \Cref{prop:pair-iff} is provided in \Cref{sec:pf-prop-pair-iff}.

\begin{proposition}\label{prop:pair-iff}
Let $\ft:\cx_0\inctosp{\fsx{1}}\cx_1\inctosp{\fsx{2}}\cdots\inctosp{\fsx{\fcnt}}\cx_\fcnt$
be a  simplex-wise filtration.
A $\dm$-simplex $\fsx{\bi}$ and a $(\dm+1)$-simplex $\fsx{\di}$, with $\bi<\di$,
form a finite pair $\pair{\bi}{\di}\in\Pers_\dm(\ft)$ if and only if both of the following 
hold.
\opt{arXiv}{\begin{enumerate}[label=(\roman*),ref=\roman*]}
\opt{SoCG}{\begin{romanenumerate}}
    \item\label{itm:prop-pair-iff-one} 
    There is a $\dm$-cycle born in $\cx_{\bi}$ which is a boundary in $\cx_{\di}$.
    \item\label{itm:prop-pair-iff-two} 
    There does not exist a $\dm$-cycle born in $\cx_{\bi}$ which is a boundary in $\cx_{\di'}$
    for $\di'<\di$.
\opt{SoCG}{\end{romanenumerate}}
\opt{arXiv}{\end{enumerate}}
\end{proposition}

\section{Definition and basic properties of persistent bounded chains}
\label{sec:pbc-properties}

In this section, we define persistent bounded chains (\Cref{dfn:pbc})
and the corresponding optimization problem (\Cref{prob:OPBC}).
After proving a property (\Cref{prop:pbc-def-less-cond}) regarding the persistent bounded chains,
we show that the 
optimal persistent bounded chain problem
is equivalent to 
the optimal persistent volume problem (\Cref{prop:pv-pbc-same}).
We provide in
\Cref{sec:pbc-vs-pcyc}
evidence that the optimal
persistent bounded chain problem is different  from
the optimal persistent cycle problem, in addition to the evidence already
provided in~\cite{obayashi2018volume}.
At the end of this section, we provide an algorithm
for computing optimal persistent bounded 1-chains.

Throughout the subsection, 
let 
\begin{equation}\label{eqn:ft}
\ft:\cx_0\inctosp{\fsx{1}}\cx_1\inctosp{\fsx{2}}\cdots\inctosp{\fsx{\fcnt}}\cx_\fcnt
\end{equation}
be an arbitrary simplex-wise filtration.

\begin{definition}[persistent bounded chain~\cite{df35b0ed59aa43b39fa24c39d77f73b6}]\label{dfn:pbc}
Let $\pair{\bi}{\di}\in\Pers_{\dm-1}(\ft)$
be a finite pair where $\dm\geq 1$.
A \emph{persistent bounded $\dm$-chain} for $\pair{\bi}{\di}$
is a $\dm$-chain $\chn$
born in $\cx_\di$ whose boundary 
is born in $\cx_\bi$, i.e.,
$\fsx{\di}\in\chn\subseteq\cx_\di$
and $\fsx{\bi}\in\del(\chn)\subseteq\cx_\bi$.
\end{definition}

See \Cref{fig:doublering} for an example of a persistent bounded 2-chain
for a 1-dimensional bar.
Note that in the definition above, we use $\dm$ to denote the dimension of a persistent
bounded chain, 
whereas in the introduction we use $\dm+1$ for its dimension. 
In the rest of the paper, we adopt the convention of using $\dm$ to denote the dimension of the main objects of interest. 
For example, when our focus is on persistent
bounded chains, we use $\dm$ for their dimension.

\begin{remark*}
Persistent bounded chains 
have indeed appeared in the ``$R=DV$ decomposition''~\cite{cohen2006vines} 
that is closely related to computing persistence barcodes,
in which $D$ is the filtered boundary matrix and $R$ is a matrix with distinct column pivots.
For each finite pair, the corresponding column of $R$ gives 
a (non-optimal) persistent cycle,
and the corresponding column of $V$ gives 
a (non-optimal) persistent bounded chain.
\end{remark*}

\begin{problem}[optimal persistent bounded $\dm$-chain problem (\OPBC{\dm})]
\label{prob:OPBC}
Given 
a simplex-wise filtration 
$\ft:\cx_0\inctosp{\fsx{1}}\cx_1\inctosp{\fsx{2}}\cdots\inctosp{\fsx{\fcnt}}\cx_\fcnt$
and a finite pair $\pair{\bi}{\di}\in\Pers_{\dm-1}(\ft)$
with $\dm\geq 1$,
this problem 
asks for a persistent bounded $\dm$-chain for $\pair{\bi}{\di}$ with the minimum weight.
\end{problem}

In this paper,
the weight of a $\dm$-chain 
$c$, denoted $\wt(c)$,
is the sum of the weights of the $\dm$-simplices of $c$,
assuming that each $\dm$-simplex is non-negatively weighted.
As mentioned,
such a weighting scheme
is the most commonly adopted in related  homology localization problems~\cite{dey2019persistent,dey2020computing,chambers2009minimum,chen2011hardness,borradaile2020minimum,blaser2024parameterized,obayashi2018volume,li2021minimal}.

We present the following fact simplifying
\Cref{dfn:pbc} which is used throughout the paper.

\begin{proposition}\label{prop:pbc-def-less-cond}
Let $\pair{\bi}{\di}\in\Pers_{\dm-1}(\ft)$
be a finite pair.
If a $\dm$-chain $\chna$ satisfies 
that $\fsx{\di}\in\chna\subseteq\cx_\di$ 
and $\del(\chna)\subseteq\cx_\bi$,
then $\chna$ is a persistent bounded $\dm$-chain
for $\pair{\bi}{\di}$.
\end{proposition}
\begin{proof}
We only need to show that $\fsx{\bi}\in\del(\chna)$.
Suppose that $\fsx{\bi}\not\in\del(\chna)$.
Let $\chnb$ be a persistent bounded $\dm$-chain
for $\pair{\bi}{\di}$.
Then, we have $\fsx{\bi}\in\del(\chna)+\del(\chnb)\subseteq\cx_\bi$
and  $\fsx{\di}\not\in\chna+\chnb\subseteq\cx_\di$.
Hence, $\del(\chna+\chnb)$ is 
a cycle born in $\cx_{\bi}$ which is a boundary in $\cx_{\di'}$
for $\di'<\di$.
This contradicts \Cref{prop:pair-iff}.
\end{proof}

\para{Equivalence to persistent volumes.}
We now relate the persistent bounded chains to
the persistent volumes considered in~\cite{schweinhart2015statistical,obayashi2018volume}.

\begin{definition}[persistent volume~\cite{schweinhart2015statistical,obayashi2018volume}]\label{dfn:pv}
Let $\pair{\bi}{\di}\in\Pers_{\dm-1}(\ft)$
be a finite pair.
A \emph{persistent $\dm$-volume} $\pv$ for 
$\pair{\bi}{\di}$
is  a persistent bounded $\dm$-chain 
for $\pair{\bi}{\di}$ containing simplices 
inserted after $\fsx{\bi}$ in $\ft$,
i.e., $\pv\subseteq\{\fsx{\bi+1},\ldots,\fsx{\di}\}$. 
\end{definition}

By definition, a persistent $\dm$-volume for 
$\pair{\bi}{\di}$
is also a persistent bounded $\dm$-chain for 
$\pair{\bi}{\di}$.
Hence, the weight of an optimal persistent bounded $\dm$-chain for 
$\pair{\bi}{\di}$ is no greater than 
the weight of
an optimal persistent $\dm$-volume for 
$\pair{\bi}{\di}$. In
\Cref{prop:pv-pbc-same}, we show that their weights are equal.
To prove \Cref{prop:pv-pbc-same}, we present the following fact,
which says that 
a persistent bounded chain 
always contains a persistent volume.

\begin{proposition}\label{prop:pbc-contain-pv}
Let $\pair{\bi}{\di}\in\Pers_{\dm-1}(\ft)$
be a finite pair.
For any persistent bounded $\dm$-chain 
$\chn$ for $\pair{\bi}{\di}$,
let $\pv$ be the $\dm$-chain
consisting of $\dm$-simplices of $\chn$
that are inserted after $\fsx{\bi}$ in $\ft$.
Then, $\pv$ is a persistent $\dm$-volume for 
$\pair{\bi}{\di}$.
\end{proposition}
\begin{proof}
We only need to show that $\pv$ is a
persistent bounded $\dm$-chain for $\pair{\bi}{\di}$.
First, we have 
$\fsx{\di}\in\pv\subseteq\cx_\di$.
Let $\bar{\chn}$ be the $\dm$-chain
consisting of $\dm$-simplices of $\chn$ that are inserted before $\fsx{\bi+1}$ in $\ft$.
We have $\pv=\chn-\bar{\chn}$.
Since
$\bar{\chn}\subseteq\cx_{\bi}$,
we have $\del(\bar{\chn})\subseteq\cx_{\bi}$,
implying that $\del(\pv)
=\del(\chn)-\del(\bar{\chn})
\subseteq\cx_{\bi}$.
By \Cref{prop:pbc-def-less-cond},
$\pv$ is a
persistent bounded $\dm$-chain for $\pair{\bi}{\di}$.
\end{proof}

\begin{theorem}\label{prop:pv-pbc-same}
For a finite pair $\pair{\bi}{\di}\in\Pers_{\dm-1}(\ft)$,
let $\ochn$ be an optimal persistent bounded $\dm$-chain for 
$\pair{\bi}{\di}$ and
let $\opv$ be the $\dm$-chain
consisting of $\dm$-simplices of $\ochn$
that are inserted after $\fsx{\bi}$ in $\ft$.
Then,
$\opv$ is an optimal persistent bounded $\dm$-chain 
and an optimal persistent $\dm$-volume for $\pair{\bi}{\di}$.
This implies that the two optimization problems 
are equivalent.
\end{theorem}
\begin{proof}
By \Cref{prop:pbc-contain-pv}, $\opv$ is a  persistent $\dm$-volume for $\pair{\bi}{\di}$.
Since $\wt(\opv)\leq\wt(\ochn)$, $\opv$ must be 
an optimal persistent bounded $\dm$-chain for $\pair{\bi}{\di}$.
This also means that 
$\opv$ is
an optimal persistent $\dm$-volume for $\pair{\bi}{\di}$,
because 
the weight of an optimal persistent bounded $\dm$-chain for $\pair{\bi}{\di}$
is no greater than that of an optimal persistent $\dm$-volume
for $\pair{\bi}{\di}$.
\end{proof}

While \Cref{prop:pv-pbc-same} shows that 
the two optimization problems are equivalent,
working with
persistent bounded chains 
simplifies our NP-hardness proof in \Cref{sec:pbc-hard} and
our algorithm design in \Cref{sec:mnfld,sec:fpt}.
This is because we have less restrictions on the $\dm$-simplices
when working with persistent bounded $\dm$-chains, 
i.e., we do not need to check whether a $\dm$-simplex
is inserted after $\fsx{\bi}$ in $\ft$.

\subsection{A warm-up algorithm for \OPBC{1}}\label{sec:alg-dim-one}
\begin{figure}[!tb]
    \centering
    \includegraphics[width=0.3\linewidth]{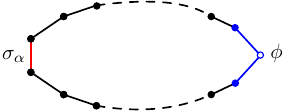}
    \caption{Finding two shortest paths between $u,v$ (vertices of $\fsx{\di}$)
    and two vertices in $\cx_\bi$ (blue vertices in the figure) 
    in the graph of $\cx_\di$, with $\fsx{\di}$ removed,
    is equivalent to finding the shortest path between $u,v$
    with the dummy vertex $\phi$ and the blue edges added.
    }
    \label{fig:traverse}
\end{figure}

Consider a pair $\pair{\bi}{\di}\in\Pers_1(\ft)$.
By \Cref{prop:pbc-def-less-cond}, to compute an optimal
persistent bounded 1-chain for $\pair{\bi}{\di}$,
we only need to compute a 1-chain with the minimum weight in $\cx_\di$
containing $\fsx{\di}$, whose boundary vertices are in $\cx_\bi$.
Let $u,v$ be the vertices of $\fsx{\di}$.
Considering removing $\fsx{\di}$ from the graph of $\cx_\di$,
the computation then amounts to finding two paths from $u,v$ to
two vertices in $\cx_\bi$ (respectively) whose sum of weights is the minimum;
see \Cref{fig:traverse}
where the blacks paths are from $u,v$ to two vertices in $\cx_\bi$.
For this, we add a dummy vertex $\phi$ and  an edge from $\phi$ to each vertex in $\cx_\bi$.
Then, finding the two paths (with the minimum sum of weights)
is equivalent to finding the shortest path between $u,v$ in
the graph (with $\fsx{\di}$ removed
and $\phi$ along with their edges added);
see \Cref{fig:traverse}.
Since $\fsx{\di}$ is negative,
$u,v$ cannot be connected by a path in $\cx_\di$ with $\fsx{\di}$ 
removed
because otherwise adding $\fsx{\di}$ in $\ft$ would create a new 1-cycle
in $\cx_\di$. 
The algorithm then works because 
a path connecting $u,v$ in the above mentioned graph must contain $\phi$.

\section{NP-hardness of computing optimal persistent bounded chains}\label{sec:pbc-hard}

In this section,
we show the NP-hardness of \OPBC{}.
We first prove the NP-hardness of \OPBC{2} in
\Cref{sec:pbc-hard-two},
and then prove the NP-hardness in general dimensions
in \Cref{sec:np-gen}.

\subsection{NP-hardness of \OPBC{2}}\label{sec:pbc-hard-two}
For the reduction in the NP-hardness proof,
we introduce below the nearest codeword problem 
which is known to be NP-hard~\cite{arora1997hardness}.

\begin{problem}[NR-CODE]
Given an $\ell\by k$ full-rank matrix $\mat$ over $\Zbb_2$ for $k<\ell$ and a vector $y_0\in (\Zbb_2)^\ell \setminus \img(\mat)$, 
find a vector in $y_0+\img(\mat)$ with the minimum \emph{Hamming weight},
where the Hamming weight of a vector is the number of non-zero entries.
\end{problem}

\begin{figure}[t]
    \centering
    \begin{subfigure}[c]{0.35\linewidth}
        \centering
        \[
        \mat^\perp =
        \begin{bNiceMatrix}[first-row,first-col]
              & T_1 & T_2 \\
            1 & 1   & 0   \\
            2 & 1   & 0   \\
            3 & 1   & 1   \\
            4 & 1   & 1   \\
            5 & 0   & 1   \\
            6 & 0   & 1
        \end{bNiceMatrix}
        \]
        \label{fig:tube-boundary}
    \end{subfigure}
    \hfill
    \begin{subfigure}[c]{0.6\linewidth}
        \centering
        \includegraphics[width=0.7\linewidth]{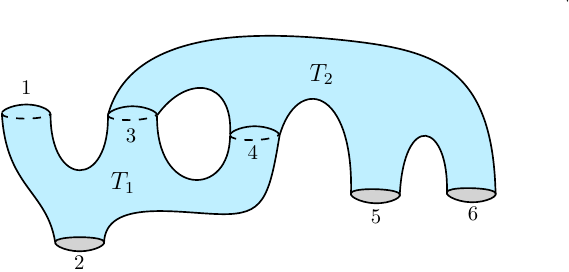}
        \label{fig:tube-cx-1}
    \end{subfigure}

    \caption{A parity check matrix $\mat^\perp$ and the corresponding tube complex.}
    \label{fig:tube-cx}
\end{figure}

We now present the main theorem of this subsection.

\begin{theorem}\label{thm:OPBCP-np}
\OPBC{2} is NP-hard.
\end{theorem}

We reduce NR-CODE to \OPBC{2},
with details of the reduction provided in the rest of the subsection.
We first describe how we construct an instance of 
\OPBC{2} from an instance of NR-CODE,
and then present a fact (\Cref{np-two-construction-contains-pair})
regarding the construction.
We finally show that a solution to the instance of 
\OPBC{2} provides a solution to the instance of NR-CODE.

\begin{proof}[Instance construction]
Given an instance $(\mat,y_0)$ of NR-CODE,
we first compute the \emph{parity check matrix} $\mat^\perp$~\cite{chen2011hardness},
which is a $(\ell-k)\by \ell$ matrix 
satisfying 
\[\ker(\mat^\perp)=\img(\mat).\]

We then construct a \emph{tube complex} $\tcx$,
whose boundary matrix is $\mat^\bot$, 
as follows.
First,
the $\ell$ columns of $\mat^\bot$ correspond to $\ell$ tubes 
$\tb_1,\ldots,\tb_\ell$ 
in $\tcx$,
and the $\ell-k$ rows of $\mat^\bot$ correspond to 
$\ell-k$ circles 
in $\tcx$.
Each $\tb_i$ is essentially a 2-sphere with holes (its boundary)
attached to the circles.
The number of holes in $\tb_i$ and how the holes are attached to 
the circles is specified by the $i$-th column  of $\mat^\bot$.
See \Cref{fig:tube-cx} for an example.
Let $\hat{y}_0$ be the set of tubes of $\tcx$ 
corresponding to 
$y_0$, i.e., $\tb_i$ is in $\hat{y}_0$ iff
the $i$-th entry of $y_0$ is 1.
Add a tube $\tilde{\tb}$ to $\tcx$ whose boundary is $\partial(\hat{y}_0)$, and
call this tube complex $\tcx'$. 

Since $\img(\mat)=\ker(\mat^\perp)=\Zyc_2(\tcx)$,
there is a natural 
bijection
between vectors in $y_0+\img(\mat)$
and chains (as sets of tubes) in $\hat{y}_0+\Zyc_2(\tcx)$.
Note that $\del(\tilde{\tb}+\hat{y}_0)=0$ and 
there is also a natural bijection
between chains in $\hat{y}_0+\Zyc_2(\tcx)$ and
cycles 
in $\tilde{\tb}+\hat{y}_0+\Zyc_2(\tcx)$.
We  have that $\tilde{\tb}+\hat{y}_0+\Zyc_2(\tcx)$ is the set of 2-cycles in $\tcx'$ containing $\tilde{\tb}$.
To see this, first note that any 2-cycle in $\tilde{\tb}+\hat{y}_0+\Zyc_2(\tcx)$
contains $\tilde{\tb}$
because $\tilde{\tb}\not\in\tcx$.
Moreover, for any 2-cycle $\zG$ of $\tcx'$ containing $\tilde{\tb}$,
we have that
$\tilde{\tb}+\hat{y}_0+\zG$ does not contain $\tilde{\tb}$
and hence belongs to $\Zyc_2(\tcx)$.

Now,
triangulate $\tcx'$ and call the resulting simplicial complex $\cx'$.
For each $\tb_i$, let $\tG_i$ be an \emph{interior} triangle in $\tb_i$,
that is, $\del(\tG_i)$ does not intersect the boundary of the triangulated $\tb_i$.
Let $\tilde{\tG}_1$ and $\tilde{\tG}_2$ be two interior triangles in $\tilde{\tb}$
such that $\del(\tilde{\tG}_1)\intsec\del(\tilde{\tG}_2)=\emptyset$.
Let $\cx=\cx'\setminus\{\tilde{\tG}_1,\tG_1,\ldots,\tG_\ell\}$
and $e$ be an edge in $\del(\tilde{\tG}_1)$.
Construct a simplex-wise filtration $\ft$ of the form 
\[\ft:\emptyset=\cx_0\inctosp{\fsx{1}}\cdots\inctosp{\fsx{\bi}}
\cx_\bi\inctosp{\fsx{\bi+1}}\cdots\inctosp{\fsx{\di}}\cx_\di=\cx,\]
where  $\cx_\bi$ 
is the closure of the set of edges
$\del(\tilde{\tG}_1)\union\partial(\tG_1)\union\cdots\union\partial(\tG_\ell)$.
We also have
$\fsx{\bi}=e$
and $\fsx{\di}=\tilde{\tG}_2$.
\end{proof}

We have the following fact regarding the above construction.

\begin{proposition}\label{np-two-construction-contains-pair}
$\Pers_1(\ft)$ contains a pair $\pair{\bi}{\di}$.
\end{proposition}
\begin{proof}
Let $\chn_i$ be the 2-chain containing all triangles in $\tb_i$,
and let $\chnx_i=\chn_i\setminus\{\tG_i\}$.
Similarly, let $\tilde{\chn}$ be the 2-chain containing all triangles in $\tilde{\tb}$,
and let $\tilde{\chnx}=\tilde{\chn}\setminus\{\tilde{\tG}_1\}$.
Since $\partial(\hat{y}_0+\tilde{\tb})=0$,
we have 
\[0=\del\left(\sum_{\tb_{i}\in\hat{y}_0}\chn_i+\tilde{\chn}\right)
=\del\left(\sum_{\tb_{i}\in\hat{y}_0}(\chnx_i+\tG_i)+\tilde{\chnx}+\tilde{\tG}_1\right).\]
This implies that 
\[\del\left(\sum_{\tb_{i}\in\hat{y}_0}\chnx_i+\tilde{\chnx}\right)
=\sum_{\tb_i\in\hat{y}_0}\del(\tG_i)+\del(\tilde{\tG}_1),\]
where $\sum_{\tb_{i}\in\hat{y}_0}\chnx_i+\tilde{\chnx}$ is a 2-chain in $\cx_\di$.
Then, $\sum_{\tb_i\in\hat{y}_0}\del(\tG_i)+\del(\tilde{\tG}_1)$ is a 1-cycle
born in $\cx_\bi$ which is a boundary in $\cx_\di$.
By \Cref{prop:pair-iff},
we only need to show that there does not exist a 1-cycle 
born in $\cx_\bi$ which is a boundary in $\cx_{\di'}$
for $\di'<\di$.
For contradiction,
suppose that
there is a 1-cycle $\cyc$
born in $\cx_\bi$ which is a boundary in $\cx_{\di'}$
for a $\di'<\di$.
The cycle must have the form
$\cyc=\del(\tilde{\tG}_1)+\del(\tG_{\aG_1})+\cdots+\del(\tG_{\aG_k})$
for some $\aG_1,\ldots,\aG_k\in\{1,\ldots,\ell\}$.
Let $\cyc=\del(\chn)$
where $\chn\subseteq\cx_{\di'}$.
Since $\del(\tilde{\tG}_1)\subseteq\del(\chn)$,
some triangles in $\tilde{\tb}$ must be in $\chn$.
Call an edge in (the triangulated) $\tilde{\tb}$
\emph{interior} if it is not on the boundary of $\tilde{\tb}$.
In order for $\del(\chn)$ to contain no interior edges of 
$\tilde{\tb}$ except for those in $\del(\tilde{\tG}_1)$,
$\chn$ must contain all simplices in $\tilde{\chnx}$.
However, this is a contradiction as $\chn$ cannot contain
$\fsx{\di}=\tilde{\tG}_2$.
\end{proof}

We not provide the proof of \Cref{thm:OPBCP-np}.

\begin{proof}[Proof of \Cref{thm:OPBCP-np}]
We show that there is a bijection $\Phi$
between
the set of 2-cycles of $\tcx'$ containing $\tilde{\tb}$
and the persistent bounded 2-chains for
$\pair{\bi}{\di}\in\Pers_1(\ft)$.
Specifically, for a 2-cycle of $\tcx'$ containing $\tilde{\tb}$,
which is of the form 
$\tilde{\tb}+\tb_{\aG_1}+\cdots+\tb_{\aG_k}$,
$\aG_1,\ldots,\aG_k\in\{1,\ldots,\ell\}$,
$\Phi$ maps the 2-cycle 
to the chain $D=\tilde{\chnx}+\chnx_{\aG_1}+\cdots+\chnx_{\aG_k}$.
We have $\del(D)=\del(\tilde{\tG}_1)+\del(\tG_{\aG_1})+\cdots+\del(\tG_{\aG_k})$,
$\fsx{\di}\in D$, and $\fsx{\bi}\in\del(D)$
so that $D$ is a persistent bounded 2-chain for
$\pair{\bi}{\di}$.
It is not hard to verify that $\Phi$ is injective.
To see that $\Phi$ is surjective,
let $D$ be any persistent bounded 2-chain for
$\pair{\bi}{\di}$.
Since $\del(D)\in\Zyc_1(\cx_\bi)$, 
we have
$\del(D)=\del(\tilde{\tG}_1)+\del(\tG_{\aG_1})+\cdots+\del(\tG_{\aG_k})$
for $\aG_1,\ldots,\aG_k\in\{1,\ldots,\ell\}$.
Hence,
$D':=D+\tilde{\tG}_1+\tG_{\aG_1}+\cdots+\tG_{\aG_k}$ 
is a 2-cycle in $\cx'$.
We then have
$D'=\tilde{\chn}+\chn_{\aG_1}+\cdots+\chn_{\aG_k}$
because 
if a 2-cycle of $\cx'$ contains
some simplices in a chain $\chn_i$ (resp.\ $\tilde{\chn}$),
the cycle must contain all simplices in $\chn_i$ (resp.\ $\tilde{\chn}$).
Hence, $D=\tilde{\chnx}+\chnx_{\aG_1}+\cdots+\chnx_{\aG_k}$.
We then have that 
$\Phi$ maps the
2-cycle $\tilde{\tb}+\tb_{\aG_1}+\cdots+\tb_{\aG_k}$
of $\tcx'$ 
to $D$.

To summarize, we have the following bijections.
\begin{equation*}
\begin{tikzpicture}[
    baseline=(current bounding box.center),
    every node/.style={inner sep=0pt, outer sep=0pt}
]
\node (A) {$y_0+\img(\mat)$};

\node (B) [right=0.8cm of A]
    {$\hat{y}_0+\Zyc_2(\tcx)$};

\node (pairA) [right=0.8cm of B]
    {$\text{2-cycles of $\tcx'$ containing $\tilde{\tb}$}$};

\node (pairB) [below=1.2cm of pairA, xshift=2.0cm]
    {$\text{persistent bounded 2-chains for $\pair{\bi}{\di}$.}$};

\draw[<->, shorten <=2pt, shorten >=3pt]
    (A.east) -- (B.west);

\draw[<->, shorten <=2pt, shorten >=4pt]
    (B.east) -- (pairA.west);

\draw[<->, shorten <=2pt, shorten >=2pt]
    (pairA.east)
    .. controls +(2cm,-0.5cm) and +(-2cm,0.5cm) ..
    (pairB.west);

\end{tikzpicture}
\end{equation*}

Hence,
there is a bijection 
between
vectors in $y_0+\img(\mat)$
and the persistent bounded 2-chains for
$\pair{\bi}{\di}\in\Pers_1(\ft)$.
We could assign weights to triangles in $\cx$
such that the summation of the weights of all simplices in a chain $\chnx_i$
(or $\tilde{\chnx}$)
equals 1.
Then, computing the minimum persistent bounded 2-chain for 
$\pair{\bi}{\di}\in\Pers_1(\ft)$
provides a vector in $y_0+\img(\mat)$
with the minimum Hamming weight.
\end{proof}

\subsection{NP-hardness of \OPBC{\dm} for any $\dm\geq 2$}\label{sec:np-gen}

We provide the main theorem below.

\begin{theorem}\label{thm:OPBCP-np-gen}
\OPBC{\dm} is NP-hard for any $\dm\geq 2$.
\end{theorem}

To prove \Cref{thm:OPBCP-np-gen},
we first define the following.

\begin{definition}[suspension operator~\cite{ferrario2010simplicial}]
Let $\acx$ be an arbitrary simplicial complex and
$\oG_1$, $\oG_2$ be two extra vertices.
The \emph{suspension} $\sspn \acx$ of $\acx$
is a simplicial complex
\[
\begin{array}{l}
\sspn\acx:=\left\{\Set{\oG_1},\Set{\oG_2}\right\}\cup\acx\cup
\left(\bigcup_{\sG\in\acx}\left\{\oG_1\cdot\sG,\oG_2\cdot\sG\right\}\right),
\end{array}
\]
where $\oG_i\cdot\sG := \{\oG_i\}\cup\sG$
is the \emph{cone} of $\sG$ with apex $\oG_i$,
for $i=1,2$.
Let $\dmx\geq 0$.
We abuse the notations slightly and let $\sspn$ also
denote the linear map 
\[\sspn:\Chn_\dmx(\acx)\to\Chn_{\dmx+1}(\sspn\acx),\] 
where $\sspn \sG=\oG_1\cdot\sG+\oG_2\cdot\sG$ for any $\dmx$-simplex $\sG$ of $\acx$. 
\end{definition}

To prove \Cref{thm:OPBCP-np-gen}, 
we reduce \OPBC{\dm} to \OPBC{\dm+1}
for any $\dm\geq 2$. 
When presenting the proof,
we first describe how we construct an instance of 
\OPBC{\dm+1} from an instance of \OPBC{\dm}.
We then present a fact (\Cref{np-gen-construction-contains-pair})
regarding the construction.
We finally show that a solution to the instance of 
\OPBC{\dm+1} provides a solution to instance of \OPBC{\dm}.
Due to space limitations,
we provide the instance construction  in the main body of the paper
and provide the remaining details in
\Cref{sec:remain-pf-thm-OPBCP-np-gen}.

\begin{proof}[Instance construction]
Let $(\ft,\pair{\bi}{\di})$ be an instance 
of \OPBC{\dm},
where $\ft$ is of the form
\[\ft:\cx_0\inctosp{\fsx{1}}\cdots\inctosp{\fsx{\fcnt}}\cx_\fcnt=\cx,\]
and $\pair{\bi}{\di}\in\Pers_{\dm-1}(\ft)$ is a finite pair.
We can assume that complexes in $\ft$ contain simplices up to dimension $\dm$,
because if this is not true, then we can take their $\dm$-skeletons
without changing the $(\dm-1)$-dimensional persistent homology.
We construct a simplex-wise filtration
$\hat{\ft}$ of the form
\[\hat{\ft}:\hat{\cx}_0\inctosp{\oG_1}
\hat{\cx}_1\inctosp{\oG_2}
\hat{\cx}_2\inctosp{\fsx{1}}
\hat{\cx}_3\inctosp{\oG_1\cdot\fsx{1}}
\hat{\cx}_4\inctosp{\oG_2\cdot\fsx{1}}
\cdots\inctosp{\oG_2\cdot\fsx{\fcnt}}\cx_{3\fcnt+2}.\]
We have  $\hat{\cx}_{3i+2}=\sspn\cx_i$ for each $i$.
Let $\sfsx_{i}$ denote the simplex added from $\hat{\cx}_{i-1}$
to $\hat{\cx}_{i}$.
We have $\sfsx_{3i}=\fsx{i}$, $\sfsx_{3i+1}=\oG_1\cdot\fsx{i}$, 
and $\sfsx_{3i+2}=\oG_2\cdot\fsx{i}$ for each $i$.
We still need to assign weights to $(\dm+1)$-simplices in $\hat{\ft}$.
Since each $(\dm+1)$-simplex inserted in $\hat{\ft}$
is a cone of the form $\oG_i\cdot\fsx{j}$ 
for $i=1,2$ where $\fsx{j}$ is a $\dm$-simplex,
we let $\oG_i\cdot\fsx{j}$ 
have half the weight of $\fsx{j}$.   
\end{proof}

\section{Computing optimal persistent bounded $\dm$-chains for $\dm$-manifolds}\label{sec:mnfld}

In this section, we present a polynomial-time algorithm for 
computing the optimal persistent bounded $\dm$-chains for 
a filtration of a $\dm$-manifold.
Throughout the section, let 
\[\ft:\cx_0\inctosp{\fsx{1}}\cdots\inctosp{\fsx{\fcnt}}\cx_\fcnt=\cx,\]
be a filtration  where $\cx$ is a $\dm$-manifold possibly with boundary,
and let $\pair{\bi}{\di}$ be a finite pair in $\Pers_{\dm-1}(\ft)$.
We adopt a  simple search strategy for computing an
optimal persistent bounded $\dm$-chain for $\pair{\bi}{\di}$,
with details presented in \Cref{alg:mnfld}.

\begin{algorithm}[!ht]
\caption{}
\begin{algorithmic}[1]
\Require A filtration 
$\ft:\cx_0\inctosp{\fsx{1}}\cdots\inctosp{\fsx{\fcnt}}\cx_\fcnt=\cx$
where $\cx$ is a $\dm$-manifold possibly with boundary
and a finite pair $\pair{\bi}{\di}\in\Pers_{\dm-1}(\ft)$
\Ensure 
An optimal persistent bounded $\dm$-chain for $\pair{\bi}{\di}$ 
\medskip
\State $\rchn\gets\{\fsx{\di}\}$
\While{$\exists\sx\in\del(\rchn)$ s.t.\ $\sx\not\in\cx_\bi$}\label{ln:while}
    \If{$\sx$ has only one $\dm$-coface in $\cx$}\label{ln:one-cof}
        \State \textbf{break}\label{ln:brk} 
    \EndIf    
    \State let $\sxb\in\cx$ be the $\dm$-coface of $\sx$ s.t.\ $\sxb\not\in\rchn$\label{ln:coface}
    \State $\rchn\gets\rchn\union\{\sxb\}$\label{ln:add-tau}
\EndWhile
\State\Return $\rchn$
\end{algorithmic}
\label{alg:mnfld}
\end{algorithm}

We justify \Cref{alg:mnfld} in
the rest of the section,
with the conclusion presented in \Cref{thm:mnfld-alg}.
Note that if the loop in \cref{alg:mnfld} exits via the break statement in Line~\ref{ln:brk},
the returned $\dm$-chain 
$\chn$ does not satisfy the conditions of a 
persistent bounded $\dm$-chain for $\pair{\bi}{\di}$
because $\del(\chn)\not\subseteq\cx_\bi$.
However, in \Cref{prop:if-never},
we show that
the break statement is never executed.
We keep Lines~\ref{ln:one-cof} and~\ref{ln:brk} at first to facilitate the justification of the algorithm, 
as it was not clear a priori whether 
we could encounter a $(\dm-1)$-simplex  $\sx$ in Line~\ref{ln:coface}
with only one $\dm$-coface.
Specifically, 
\Cref{prop:mnfold-alg-conn,prop:any-pbc-contains},
which are used to prove \Cref{prop:if-never},
do not assume that the break statement is never executed.

For the justification,
we first define the following.

\begin{definition}[$\dm$-path]\label{dfn:p-path}
For two $\dm$-simplices $\asx',\asx''\in\cx$,
a \emph{$\dm$-path} between $\asx'$ and $\asx''$
is a sequence of $\dm$-simplices $\asxy_0=\asx',\asxy_1,\ldots,\asxy_{k-1},\asxy_k=\asx''$
such that  any two $\asxy_{i},\asxy_{i+1}$ share a common  $(\dm-1)$-face. 
\end{definition}

\begin{proposition}\label{prop:mnfold-alg-conn}
Let $\rchn$ be the $\dm$-chain returned by \Cref{alg:mnfld}. Then,
for any $\sxb\in\rchn$, there is a  $\dm$-path between $\fsx{\di}$
and $\sxb$  
where each consecutive simplices 
share a $(\dm-1)$-face
not in $\cx_\bi$.
\end{proposition}
\begin{proof}
We prove this by induction on the step of the algorithm. 
At the beginning of \Cref{alg:mnfld}, $\rchn=\{\fsx{\di}\}$
and the claim is trivially true. 
Suppose that the claim is true at a certain time during the execution of \Cref{alg:mnfld}.
We only need to show that the claim is still true when a $\dm$-simplex
$\sxb$ is added to $\rchn$
in Line \ref{ln:add-tau}.
Since 
$\sx\in\del(\rchn)$ before $\sxb$ is added to $\rchn$,
there is another $\dm$-coface $\sxb'$ of $\sx$ that is added to $\rchn$
before $\sxb$.
Then,  by the inductive hypothesis,
there is a $\dm$-path 
$\bar{\sxb}_0,\ldots,\bar{\sxb}_{\ell}$
between $\fsx{\di}$ and $\sxb'$ 
where each consecutive simplices 
share a $(\dm-1)$-face
not in $\cx_\bi$.
Hence,
$\bar{\sxb}_0,\ldots,\bar{\sxb}_{\ell},\sxb$
is a $\dm$-path between $\fsx{\di}$ and $\sxb$ 
satisfying the condition in the claim,
where $\bar{\sxb}_{\ell}$ and $\sxb$ share the 
$(\dm-1)$-face $\sx\not\in\cx_\bi$.
\end{proof}

\begin{proposition}\label{prop:any-pbc-contains}
Let $\rchn$ be the $\dm$-chain returned by \Cref{alg:mnfld},
and let $\bar{\chn}$ be any persistent bounded $\dm$-chain for $\pair{\bi}{\di}\in\Pers_{\dm-1}(\ft)$.
Then, $\chn\subseteq\bar{\chn}$.
\end{proposition}
\begin{proof}
For contradiction,
suppose that there is a $\sxb\in\chn\setminus\bar{\chn}$.
By \Cref{prop:mnfold-alg-conn}, 
there is a $\dm$-path $\bar{\sxb}_0,\ldots,\bar{\sxb}_{\ell}$
between $\fsx{\di}$
and $\sxb$  
where each consecutive simplices 
share a $(\dm-1)$-face 
not in $\cx_\bi$.
Since $\fsx{\di}\in\bar{\chn}$ and $\sxb\not\in\bar{\chn}$, there is an $0\leq i<\ell$ s.t.\ 
$\bar{\sxb}_i\in\bar{\chn}$
and $\bar{\sxb}_{i+1}\not\in\bar{\chn}$.
Suppose that $\bar{\sxb}_{i}$ and $\bar{\sxb}_{i+1}$ share a $(\dm-1)$-face $\sx'\not\in\cx_\bi$.
We then have $\sx'\in\del(\bar{\chn})$,
contradicting that $\del(\bar{\chn})\subseteq\cx_\bi$.
\end{proof}

\begin{proposition}\label{prop:if-never}
The condition in the if statement in Line~\ref{ln:one-cof} of \Cref{alg:mnfld} can never be true.
\end{proposition}
\begin{proof}
For contradiction, suppose 
at a certain time of the algorithm,
the simplex $\sx$ in Line~\ref{ln:one-cof}
has only one $\dm$-coface $\sxb$ in $\cx$.
Since $\sx\in\del(\rchn)$ at the time, we have
$\sxb\in\rchn$.
Let $\bar{\chn}$ be a persistent bounded $\dm$-chain for $\pair{\bi}{\di}\in\Pers_{\dm-1}(\ft)$.
By \Cref{prop:any-pbc-contains},
$\rchn\subseteq\bar{\chn}$,
meaning that $\sxb\in\bar{\chn}$.
Since $\sxb$  is the only $\dm$-coface of $\sx$ in $\cx$,
we have $\sx\in\partial(\bar{\chn})$, where $\sx\not\in\cx_\bi$.
This contradicts that $\del(\bar{\chn})\subseteq\cx_\bi$. 
\end{proof}

For proving  \Cref{thm:mnfld-alg}, we also need the following fact.

\begin{proposition}\label{prop:alg-mnfld-returns-pbc}
The chain $\rchn$ returned by \Cref{alg:mnfld}
is a persistent bounded $\dm$-chain for 
$\pair{\bi}{\di}\in\Pers_{\dm-1}(\ft)$.
\end{proposition}
\begin{proof}
First, we have $\fsx{\di}\in\rchn$.
Also,
by \Cref{prop:if-never},
the while loop in \Cref{alg:mnfld} ends because
there does not exist a $\sx\in\del(\rchn)$ with $\sx\not\in\cx_\bi$.
We then have $\del(\rchn)\subseteq\cx_\bi$.
Let $\bar{\chn}$ be a persistent bounded $\dm$-chain 
for $\pair{\bi}{\di}\in\Pers_{\dm-1}(\ft)$.
By \Cref{prop:any-pbc-contains},
$\rchn\subseteq\bar{\chn}\subseteq\cx_\di$.
Then, by \Cref{prop:pbc-def-less-cond},
$\rchn$ is a persistent bounded $\dm$-chain for 
$\pair{\bi}{\di}\in\Pers_{\dm-1}(\ft)$.
\end{proof}

\begin{theorem}\label{thm:mnfld-alg}
Let $\cx$ be a $\dm$-manifold with $\scnt{}$ number of $\dm$-simplices
and let $\ft$ be a  filtration of $\cx$.
The optimal persistent bounded $\dm$-chain for 
a pair of $\Pers_{\dm-1}(\ft)$
can be computed in $O(\scnt{})$ or $O(\scnt{}\log \scnt{})$ time,
depending on the representation of the simplices. 
\end{theorem}
\begin{proof}
The correctness of \Cref{alg:mnfld}
follows from \Cref{prop:any-pbc-contains},
\Cref{prop:alg-mnfld-returns-pbc}, and
the fact that $\dm$-simplices of $\cx$ have non-negative weights.

To see the time complexity,
let $\scnt{\dm-1}$ be the number of $(\dm-1)$-simplices of $\cx$.
Since each $(\dm-1)$-simplex of $\cx$ is a face of a $\dm$-simplex, 
we have $\scnt{\dm-1}=O(\scnt{})$ assuming that $\dm$ is a constant.
We assume that all $\dm$-simplices (resp.\ $(\dm-1)$-simplices)
of $\cx$ are indexed from 
$0,\ldots,\scnt{}-1$ (resp.\ $0,\ldots,\scnt{\dm-1}-1$),
and the boundary of each $\dm$-simplex is represented as a list of 
indices of $(\dm-1)$-simplices.
If $\dm$- and $(\dm-1)$-simplices in $\cx$ are not represented in this way,
e.g., each $\dm$- or $(\dm-1)$-simplex is a list of indices of vertices,
then it takes $O(\scnt{}\log \scnt{})$ preprocessing time 
to convert to such a representation
using a balanced binary search tree as lookup table.
We represent the chain $\del(\rchn)$ as a 0-1 vector stored in an array.
Then, adding $\del(\sxb)$ to $\del(\rchn)$ in each iteration
takes constant time.
We use the \emph{sparse set}~\cite{briggs1993efficient} data structure
to maintain the set of simplices in $\del(\rchn)$
that are not in $\cx_\bi$,
where adding, removing, or retrieving an element
from the sparse set
each takes constant time.
Hence, other than the possible preprocessing step
for converting the representation,
the rest of \Cref{alg:mnfld} takes $O(\scnt{})$ time.
\end{proof}

\begin{remark}
\Cref{alg:mnfld} indeed works
for a \emph{$\dm$-pseudomanifold}
(a pure $\dm$-complex where each $(\dm-1)$-simplex has one or two
$\dm$-cofaces)
because \Cref{alg:mnfld} does not rely on the assumption that 
each point in $|\cx|$ has a neighborhood homeomorphic
to $\Real^\dm$.
It also works
for a \emph{weak $\dm$-pseudomanifold}~\cite{dey2020computing}
(a complex where each $(\dm-1)$-simplex has no more than
two $\dm$-cofaces) because the search in \Cref{alg:mnfld}
would never encounter a $(\dm-1)$-simplex $\sx$ in $\del(\rchn)$
having no $\dm$-cofaces.
\end{remark}

\section{Fixed-parameter tractability}\label{sec:fpt}

In this section, we 
generalize the search algorithm in \Cref{sec:mnfld}
and present a fixed-parameter tractable (FPT) algorithm 
for computing 
optimal persistent bounded $\dm$-chains,
for arbitrary filtrations and arbitrary $\dm$.
The algorithm is
parameterized by the solution size $\ss$ (the 
number of simplices in an optimal persistent bounded
$\dm$-chain) and the maximum coface degree $\cfd$ 
(the maximum number of $\dm$-cofaces of any $(\dm-1)$-simplex). 

The procedure,
described in \Cref{alg:param}, 
applies a bounded-depth search
and is inspired by an FPT algorithm 
presented in~\cite{blaser2024parameterized}
for computing an \emph{optimal bounded $\dm$-chain} for a $(\dm-1)$-boundary
in a fixed complex.
In \Cref{alg:param}, the variable $\Q$ is a queue
containing $\dm$-chains
at the front of the search,
and $\visited$ contains 
$\dm$-chains that are visited by the search.
For a chain $\chn$, 
let its \emph{size} $\cs{\chn}$
be its number of simplices.
In each iteration, \Cref{alg:param}
takes a $\dm$-chain $\chn$ from $\Q$
and tries to add a $\dm$-simplex to $\chn$
for the search if $\cs{\chn}$ is less than the given threshold $\ss$.
Note that the algorithm takes an arbitrary (but fixed) $\sigma$ 
in Line~\ref{ln:param-alg-if}
and then tries all its cofaces to extend $\chn$.  
We are not exhausting
all boundary simplices of $\chn$ that are not in $K_b$.

Also note that \Cref{alg:param} is not 
a direct adaption of the algorithm in~\cite{blaser2024parameterized}. 
To compute an optimal bounded $\dm$-chain for a given $(\dm-1)$-boundary $U$,
the algorithm in~\cite{blaser2024parameterized} starts with the given $U$
and an empty $\dm$-chain $L$. The search then continuously adds a coface of a 
$(\dm-1)$-simplex of $U$ to $L$ until $U$ becomes empty.
Our algorithm does not have a given $(\dm-1)$-cycle $U$ as a start.
Hence, our algorithm starts from the $\dm$-chain $\{\fsx{\di}\}$
and continuously adds a coface of a 
$(\dm-1)$-simplex on its boundary, until the boundary of the $\dm$-chain
is included in $\cx_\bi$. This makes the justifications of the algorithms
different.

\begin{algorithm}[!ht]
\caption{}
\begin{algorithmic}[1]
\Require A filtration 
$\ft:\cx_0\inctosp{\fsx{1}}\cdots\inctosp{\fsx{\fcnt}}\cx_\fcnt$, 
a finite pair $\pair{\bi}{\di}\in\Pers_{\dm-1}(\ft)$,
and the solution size $\ss$
\Ensure 
An optimal persistent bounded $\dm$-chain for $\pair{\bi}{\di}$ 
\medskip
\State $\Q\gets[\{\fsx{\di}\}]$
\State $\visited\gets[\:]$
\While{$\Q$ is not empty}
    \State remove the first element $\chn$ from $\Q$ and add $\chn$ to $\visited$\label{ln:remove-Q}
    \If{$\cs{\chn}<\ss$ and $\exists\sx\in\del(\chn)$ s.t.\ $\sx\not\in\cx_\bi$}\label{ln:param-alg-if}
        \ForEach{$\sxb\in\cx_\di\setminus\chn$ that is a $\dm$-coface of $\sx$}
        \State append $\chn\union\{\sxb\}$ to $\Q$\label{ln:append-Q}
        \EndFor
    \EndIf    
\EndWhile
\State 
return the $\dm$-chain with minimum weight in $\visited$
whose boundary is in $\cx_\bi$
\end{algorithmic}
\label{alg:param}
\end{algorithm}

We justify \Cref{alg:param} in the rest of the section.
The gist of the proof is to show that
no matter which $\sx$ we choose in Line~\ref{ln:param-alg-if}
of \Cref{alg:param}, there exists a coface $\sxb$ of $\sx$ to 
get us one step closer to the optimal solution.

We first present \Cref{prop:param-alg-seq}
that helps prove the conclusion (\Cref{thm:param-alg}).

\renewcommand{\chnx}{A}
\begin{proposition}\label{prop:param-alg-seq}
Let $\ochn$ be an optimal persistent bounded $\dm$-chain
for $\pair{\bi}{\di}\in\Pers_{\dm-1}(\ft)$,
where $\cs{\ochn}\leq\ss$.
There is a sequence of $\dm$-chains 
\begin{equation*}
\chnx_1=\{\sxb_1=\fsx{\di}\},
\chnx_2=\{\sxb_1,\sxb_2\},\ldots,\chnx_\ell=\{\sxb_1,\ldots,\sxb_\ell\}
\end{equation*}
satisfying the following.
\begin{itemize}
    \item $\chnx_i\in\visited$ and $\chnx_i\subseteq\ochn$ for each $i$, where $\visited$ is the  
    list of visited $\dm$-chains in \Cref{alg:param}.
    \item $\del(\chnx_i)\not\subseteq\cx_\bi$ for $i<\ell$
    and $\del(\chnx_\ell)\subseteq\cx_\bi$.
\end{itemize}
\begin{proof}
We inductively construct 
the following sequence of $\dm$-chains 
\[S_i=\chnx_1,\ldots,\chnx_i\]
as in the proposition for $i=1,\ldots,\ell$.
First, let 
\[S_1=\chnx_1\text{, where }\chnx_1=\{\fsx{\di}\}.\]
Obviously,
$\chnx_1\in\visited$ and $\chnx_1\subseteq\ochn$.
If $\del(\chnx_1)\subseteq\cx_\bi$,
we stop the construction
and let $\ell=1$;
otherwise, we continue.

Suppose we already have a sequence of $\dm$-chains 
\[S_i=\chnx_1,\ldots,\chnx_i\] 
for a certain $i$
such that $\chnx_j\in\visited$, $\chnx_j\subseteq\ochn$ for $j\leq i$,
and $\del(\chnx_j)\not\subseteq\cx_\bi$ for $j<i$.
We can assume that $\del(\chnx_i)\not\subseteq\cx_\bi$
because otherwise we can stop and let $\ell=i$.
Consider the time during the execution of \Cref{alg:param},
when $\chnx_i$ is removed from $\Q$ in Line \ref{ln:remove-Q}.
Since 
$\del(\ochn)\subseteq\cx_\bi$,
we have 
$\chnx_i\subsetneq\ochn$,
implying that  $\cs{\chnx_i}<\cs{\ochn}\leq\ss$.
Let $\sx$ be the $(\dm-1)$-simplex from $\del(\chnx_i)$
picked by Line \ref{ln:param-alg-if} of the algorithm
satisfying $\sx\not\in\cx_\bi$.
There must be a $\sxb_{i+1}\in\ochn\setminus\chnx_i$
which is a coface of $\sx$
because otherwise $\sx$ would be in $\del(\ochn)$,
contradicting the fact that $\del(\ochn)\subseteq\cx_\bi$.
Let $\chnx_{i+1}=\chnx_{i}\union\{\sxb_{i+1}\}$.
We have $\chnx_{i+1}\subseteq\ochn$.
Moreover, since $\sxb_{i+1}\in\ochn\setminus\chnx_i$
and $\ochn\subseteq\cx_\di$,
$\chnx_{i+1}$ would be appended to $\Q$
in Line \ref{ln:append-Q} after $\chnx_i$ is removed from $\Q$
in Line \ref{ln:remove-Q}.
We then let 
$S_{i+1}=\chnx_1,\ldots,\chnx_{i+1}$.
If $\del(\chnx_{i+1})\subseteq\cx_\bi$,
we stop
and let $\ell=i+1$;
otherwise, we continue.

The above construction finishes in finite steps
because $\del(\ochn)\subseteq\cx_\bi$.
When the construction stops, 
we obtain a sequence of $\dm$-chains
satisfying the condition in the proposition.
\end{proof}
\end{proposition}
\renewcommand{\chnx}{B}

\begin{theorem}\label{thm:param-alg}
Let $\ft:\cx_0\inctosp{\fsx{1}}\cdots\inctosp{\fsx{\fcnt}}\cx_\fcnt$ 
be a filtration, $\pair{\bi}{\di}$ be a finite pair of $\Pers_{\dm-1}(\ft)$,
$\scnt{}$ be the number of $\dm$-simplices of $\cx_\di$,
$\cfd$ 
be the maximum number of $\dm$-cofaces of any $(\dm-1)$-simplex of $\cx_\di$,
and $\ss$ be 
the size of an optimal persistent bounded $\dm$-chain
for $\pair{\bi}{\di}$.
There is an $O((\cfd-1)^\ss\mathrm{poly}(\scnt{}))$-time algorithm that returns an optimal persistent bounded $\dm$-chain for $\pair{\bi}{\di}$,
where $\mathrm{poly}(\scnt{})$ denotes a polynomial in $\scnt{}$.
\end{theorem}
\begin{proof}
Let $\ochn$ be an
optimal persistent bounded $\dm$-chain  for $\pair{\bi}{\di}$ 
with $\cs{\ochn}\leq\ss$.
Let $\chn_1,\ldots,\chn_\ell$ be the sequence of chains
as stated in \Cref{prop:param-alg-seq}
for $\ochn$,
and let $\chn=\chn_\ell$.
We have $\chn\in\visited$, $\fsx{\di}\in\chn$, and $\del(\chn)\subseteq\cx_\bi$,
where $\visited$ is the list in \Cref{alg:param}.
By \Cref{prop:pbc-def-less-cond}, $\chn$ is a persistent bounded $\dm$-chain for $\pair{\bi}{\di}$.
Also, since $\chn\subseteq\ochn$, we have $\wt(\chn)\leq\wt(\ochn)$,
meaning that $\chn$ is an optimal persistent bounded $\dm$-chain for $\pair{\bi}{\di}$.
The correctness of \Cref{alg:param} then follows.

To justify the complexity,
note that in each iteration of \Cref{alg:param}, we only take a certain simplex $\sx$ in
$\del(\chn)$ and visit the $\dm$-cofaces of $\sx$.
Hence, the degree of a node in the search tree of the algorithm is no more than $\cfd-1$.
Since the search depth is no more than $\ss$,
the total number of nodes visited is no more than $(\cfd-1)^\ss$. 
\end{proof}

\opt{arXiv}{\opt{nonanonym}{\section*{Acknowledgments}
T.\ Hou was supported by NSF fund CCF-2439255.
A.\ Nayyeri was supported by NSF funds CCF-1941086 and CCF-2311180.}}

\bibliographystyle{plainurl}
\bibliography{refs}
\appendix
\crefalias{section}{appendix}
\crefname{appendix}{appendix}{appendices}
\Crefname{appendix}{Appendix}{Appendices}

\section{Non-equivalence of the optimal persistent volume problem
and the optimal persistent cycle problem}
\label{sec:pbc-vs-pcyc}

In this section, we provide evidence for the
non-equivalence of the optimal persistent volume problem
and the optimal persistent cycle problem,
in addition to the evidence already provided in~\cite{obayashi2018volume}.
Specifically, Section 6.2 of \cite{obayashi2018volume} 
presents several examples where the optimal persistent cycles for a pair
are different from
the boundaries of the optimal persistent volumes
for the pair.
We formulate the non-equivalence using the 
optimal persistent bounded chain problem
defined in \Cref{sec:pbc-properties}
(which is equivalent to the optimal persistent volume problem
as shown in \Cref{prop:pv-pbc-same}).
By doing this, 
we are able to 
establish a bidirectional
association between
persistent bounded $\dm$-chains and
persistent $(\dm-1)$-cycles  
for the same $\dm$-pair 
(\Cref{prop:pbc-perscyc}).
However, the association is not bijective (\Cref{obsv:one-cyc-multi-chn})
and not weight-preserving (\Cref{obsv:pers-cyc-chn-wt-mismatch}).
This indicates that 
the optimal persistent bounded chain problem
is different from
the optimal persistent cycle problem.

We first formally define persistent cycles as follows.

\begin{definition}[persistent cycle]\label{dfn:perscyc}
Let $\ft:\cx_0\inctosp{\fsx{1}}\cx_1\inctosp{\fsx{2}}\cdots\inctosp{\fsx{\fcnt}}\cx_\fcnt$ be a simplex-wise filtration
and let $\pair{\bi}{\di}\in\Pers_{\dm}(\ft)$ be a  finite pair.
A \emph{persistent $\dm$-cycle} for $\pair{\bi}{\di}$
is a $\dm$-cycle $\cyc$
such that
  $\cyc$ is
born in $\cx_\bi$
and becomes a boundary in $\cx_\di$, i.e., 
$\fsx{\bi}\in\cyc\subseteq\cx_\bi$,
$\cyc\not\in\Bnd_\dm(\cx_{\di-1})$,
and $\cyc\in\Bnd_\dm(\cx_{\di})$.
\end{definition}

Note that persistent cycles can also be defined
for infinite pairs~\cite{dey2019persistent}.
We only provide the definition for finite pairs
that are relevant to the persistent bounded chains
studied in this paper.
We then have the following optimization problem
for persistent cycles.

\begin{problem}[optimal persistent $\dm$-cycle problem (\OPC{\dm})]\label{prob:OPC}
Given 
a simplex-wise filtration 
$\ft:\cx_0\inctosp{\fsx{1}}\cx_1\inctosp{\fsx{2}}\cdots\inctosp{\fsx{\fcnt}}\cx_\fcnt$
and a finite pair $\pair{\bi}{\di}\in\Pers_\dm(\ft)$,
this problem 
asks for a persistent $\dm$-cycle for $\pair{\bi}{\di}$ with the minimum weight.
\end{problem}

The following proposition  associates
persistent bounded chains with  persistent cycles.

\begin{proposition}\label{prop:pbc-perscyc}
Let $\pair{\bi}{\di}\in\Pers_{\dm-1}(\ft)$
be a finite pair where $\dm\geq 1$.
For any persistent bounded $\dm$-chain $\chn$
for $\pair{\bi}{\di}$, 
its boundary $\del(\chn)$
is a persistent $(\dm-1)$-cycle
for $\pair{\bi}{\di}$.
Moreover,
for any persistent $(\dm-1)$-cycle $\cyc$
for $\pair{\bi}{\di}$, 
there exists a persistent bounded $\dm$-chain $\chn$
for $\pair{\bi}{\di}$ with
$\cyc=\del(\chn)$.
\end{proposition}
\begin{proof}
First consider a persistent bounded $\dm$-chain $\chn$
for $\pair{\bi}{\di}$. Let $\cyc=\del(\chn)$.
By definition, 
$\fsx{\bi}\in\cyc\subseteq\cx_\bi$.
We also 
have $\cyc\in\Bnd_{\dm-1}(\cx_{\di})$
because $\chn\subseteq\cx_{\di}$.
To show that $\cyc$ is a persistent $(\dm-1)$-cycle
for $\pair{\bi}{\di}$,
we only need to show
$\cyc\not\in\Bnd_{\dm-1}(\cx_{\di-1})$,
which follows from \Cref{prop:pair-iff}.

Now, let $\cyc$ be any persistent $(\dm-1)$-cycle 
for $\pair{\bi}{\di}$.
Since $\cyc\in\Bnd_{\dm-1}(\cx_{\di})$,
let $\chn$ be a $\dm$-chain in $\cx_\di$ with $\cyc=\del(\chn)$.
To show that $\chn$ is a 
persistent bounded $\dm$-chain for $\pair{\bi}{\di}$,
we only need to show $\fsx{\di}\in\chn$.
Suppose instead that $\fsx{\di}\not\in\chn$.
Then, $\chn\subseteq\cx_{\di-1}$,
meaning that $\cyc\in\Bnd_{\dm-1}(\cx_{\di-1})$,
contradicting to the fact that $\cyc\not\in\Bnd_{\dm-1}(\cx_{\di-1})$.
\end{proof}

While
\Cref{prop:pbc-perscyc} says that 
persistent $(\dm-1)$-cycles and 
persistent bounded $\dm$-chains
for the same pair 
have a bidirectional
association,
the fact below indicates
that the association is not bijective.

\begin{observation}\label{obsv:one-cyc-multi-chn}
There exist a finite pair $\pair{\bi}{\di}\in\Pers_{\dm-1}(\ft)$
and a persistent $(\dm-1)$-cycle $\cyc$
for $\pair{\bi}{\di}$
such that there are
multiple persistent bounded $\dm$-chains
for $\pair{\bi}{\di}$
whose boundaries
equal $\cyc$.
\end{observation}

\begin{figure}[!tb]
    \centering
    \includegraphics[width=0.9\linewidth]{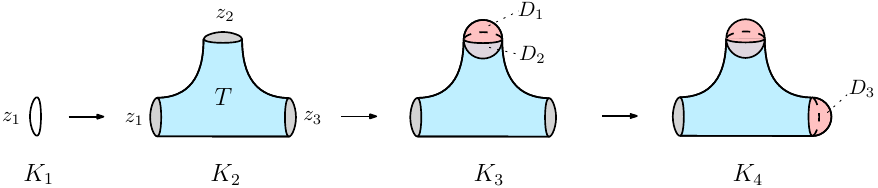}
    \caption{A filtration $\ft$ illustrating \Cref{obsv:one-cyc-multi-chn}.}
    \label{fig:3-hole-tube}
\end{figure}

To see \Cref{obsv:one-cyc-multi-chn},
consider the example  in \Cref{fig:3-hole-tube}.
We build a filtration $\ft$ as follows: $\cx_0=\emptyset$.
$\cx_1$ contains only the cycle $\cyc_1$.
$\cx_2$ contains a sphere with three holes 
denoted as $\tb$.
$\cx_3$ is derived from $\cx_2$
by attaching two discs $D_1$, $D_2$
whose boundaries are both identified with $\cyc_2$.
$\cx_4$ is derived from $\cx_3$
by attaching another disc $D_3$
whose boundary is identified with $\cyc_3$.
Note that we could easily triangulate the spaces
and make the filtration simplex-wise.
We have that $\Pers_1(\ft)$ contains an  interval $[1,4)$,
with $\cyc_1$ being a persistent 1-cycle that is born in $\cx_1$
and becomes a boundary in $\cx_4$.
Moreover, the  interval has two persistent bounded 2-chains 
$T+D_1+D_3$ and $T+D_2+D_3$ whose boundaries are both $\cyc_1$.

\begin{figure}[!tb]
    \centering
    \includegraphics[width=\linewidth]{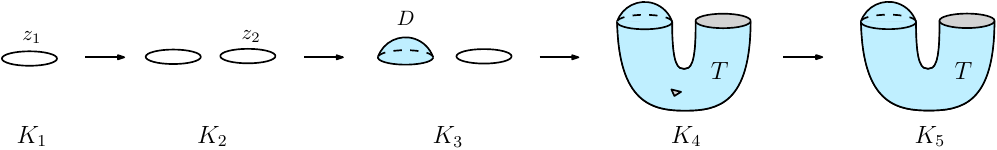}
    \caption{A filtration $\ft$ illustrating \Cref{obsv:pers-cyc-chn-wt-mismatch},
    where $K_2$ and $K_3$ differ by the cap $D$,
    $K_3$ and $K_4$ differ by the tube $T$ (with one triangle missing),
    and $K_5$ adds the missing triangle.
    }\label{fig:smaller-cyc-larger-chn}
\end{figure}

The following observation says that
the bidirectional association between persistent bounded chains 
and persistent cycles is not weight-preserving.

\begin{observation}\label{obsv:pers-cyc-chn-wt-mismatch}
For a finite pair of $\Pers_{\dm-1}(\ft)$,
a persistent $(\dm-1)$-cycle with a comparatively
small (resp.\ large) weight may correspond to 
a persistent bounded $\dm$-chain with a comparatively
large (resp.\ small) weight.
\end{observation}

To see \Cref{obsv:pers-cyc-chn-wt-mismatch},
consider the example in \Cref{fig:smaller-cyc-larger-chn}.
There are two persistent 1-cycles $\cyc_2$ and $\cyc_1+\cyc_2$
for the interval $[2,5)\in\Pers_1(\ft)$.
The cycle $\cyc_2$ corresponds to the persistent bounded 2-chain $D+T$,
and the cycle $\cyc_1+\cyc_2$ corresponds to the persistent bounded 2-chain $T$.
We have that $\cyc_2$ has a smaller weight than $\cyc_1+\cyc_2$ 
but $D+T$ has a larger weight than $T$.

\Cref{obsv:one-cyc-multi-chn,obsv:pers-cyc-chn-wt-mismatch} indicate that 
algorithmic or hardness results 
established for \OPC{} do not extend to \OPBC{} automatically.
This motivates a dedicated study of \OPBC{}.

\section{Proof of \Cref{prop:pair-iff}}\label{sec:pf-prop-pair-iff}

We first have the following standard fact.
\begin{fact}\label{fact:dim-pm-one}
Let 
$\ft:\cx_0\inctosp{\fsx{1}}\cx_1\inctosp{\fsx{2}}\cdots\inctosp{\fsx{\fcnt}}\cx_\fcnt$
be a simplex-wise filtration.
Then, for each $\cx_{i-1}\inctosp{\fsx{i}}\cx_{i}$,
$\dim(\Hm_\dm(\cx_{i}))=\dim(\Hm_\dm(\cx_{i-1}))\pm 1$.
\end{fact}

By \Cref{fact:dim-pm-one}, we could alternatively define the positivity and
negativity of a simplex as follows.
\begin{definition}
Let $\ft:\cx_0\inctosp{\fsx{1}}\cx_1\inctosp{\fsx{2}}\cdots\inctosp{\fsx{\fcnt}}\cx_\fcnt$
be a simplex-wise filtration.
A simplex $\fsx{i}$ is called \emph{positive} if
$\dim(\Hm_\dm(\cx_{i}))=\dim(\Hm_\dm(\cx_{i-1}))+1$,
and is called \emph{negative}
if $\dim(\Hm_\dm(\cx_{i}))=\dim(\Hm_\dm(\cx_{i-1}))-1$.
\end{definition}

For the proof, we present \Cref{alg:pers}
that computes $\Pers_\dm(\ft)$ for a simplex-wise filtration $\ft$.
The correctness of \Cref{alg:pers} can be proved
by showing that the algorithm iteratively
provides an interval decomposition of the module $\Hm_\dm(\ft^i)$ for each filtration $\ft^i:\cx_0\incto\cdots\incto\cx_i$.
Alternatively,
\Cref{alg:pers} can be viewed
as an adaption of an algorithm for computing \emph{zigzag persistence} (an extension of persistent homology
by allowing simplex deletions),
presented in~\cite{DBLP:conf/soda/Dey0M25},
to the case of non-zigzag persistence.
We omit the details of the justification.

\begin{algorithm}
\caption{}
\label{alg:pers}
\begin{algorithmic}[1]
\Require  A simplex-wise filtration $\ft:\cx_0\inctosp{\fsx{1}}\cx_1\inctosp{\fsx{2}}\cdots\inctosp{\fsx{\fcnt}}\cx_\fcnt$

\Ensure $\Pers_\dm(\ft)$

\medskip

\State $G\leftarrow\emptyset$
\For{$i\leftarrow 1,\dots,\fcnt$}
  \If {$\fsx{i}$ is a positive $\dm$-simplex}
    \State find a $\dm$-cycle $\cyc_i$ in $\cx_i$ containing $\fsx{i}$\label{ln:find-pos-cyc}
    \State $G\gets G\union\{\cyc_i\}$
  \EndIf
  \If {$\fsx{i}$ is a negative $(\dm+1)$-simplex}
  \State \parbox[t]{0.9\linewidth}{%
      \hangindent=2em
    \hangafter=1
        find the (unique) subset of cycles in $G$,
    $\{\cyc_{\iG_j}\}_{j=1,\ldots,k}$,
    s.t.\ 
    $\sum_{j=1}^{k}[\cyc_{\iG_j}]=[\del(\fsx{i})]$,
    where each homology class belongs to $\Hm_{\dm}(\cx_i)$
    }
  \State $\iG_*\gets\max\{\iG_1,\ldots,\iG_k\}$
  \State add the pair $(\fsx{\iG_*},\fsx{i})$ to $\Pers_\dm(\ft)$
  \State $G\gets G\setminus\{\cyc_{\iG_*}\}$

  \EndIf
\EndFor
\ForEach{$\cyc_i\in G$}
\State add $(\fsx{i},\infty)$ to $\Pers_\dm(\ft)$
\EndFor
\end{algorithmic}
\end{algorithm}

\begin{proof}[Proof of \Cref{prop:pair-iff}]
To prove the ``only if'' part of the proposition,
suppose that
$(\fsx{\bi},\fsx{\di})$
forms a finite pair in $\Pers_\dm(\ft)$.
Condition (\ref{itm:prop-pair-iff-one})  
in the proposition follows from the existence of
a persistent $\dm$-cycle for $\pair{\bi}{\di}$.
To prove Condition (\ref{itm:prop-pair-iff-two}), 
suppose that there is a $\dm$-cycle $\cyc$ born in $\cx_{\bi}$ which is a boundary in $\cx_{\di'}$
for $\di'<\di$.
Then, in the iteration that processes $\fsx{\bi}$ (a positive $\dm$-simplex)
in \Cref{alg:pers},
we could let $\cyc_\bi=\cyc$ in Line~\ref{ln:find-pos-cyc} 
of the algorithm.
Suppose that $\cyc_\bi$ becomes a boundary in
$\cx_{\di''}$,
where $\di''<\di$,
that is, $\cyc_\bi\not\in\Bnd_{\dm}(\cx_{\di''-1})$
and $\cyc_\bi\in\Bnd_{\dm}(\cx_{\di''})$.
Then, at the beginning of the iteration that processes 
$\fsx{\di''}$, we have that $\fsx{\bi}$ is not paired yet
(i.e., $\cyc_\bi\in G$)
because $\fsx{\bi}$ is paired with $\fsx{\di}$ and
$\di''<\di$.
Since
$\cyc_\bi\not\in\Bnd_{\dm}(\cx_{\di''-1})$ and $\cyc_\bi\in\Bnd_{\dm}(\cx_{\di''})$,
$\fsx{\di''}$ is a negative $(\dm+1)$-simplex
and $[\cyc_\bi]=[\del(\fsx{\di''})]$ in $\cx_{\di''}$.
Then, by the procedure of \Cref{alg:pers},
$\fsx{\bi}$ shall form a pair with $\fsx{\di''}$ in $\Pers_\dm(\ft)$,
which is a contradiction.

We now prove the ``if'' part of the proposition.
Let $\cyc$ be a $\dm$-cycle born in $\cx_{\bi}$ which is a boundary in $\cx_{\di}$.
Since there is not a $\dm$-cycle born in $\cx_{\bi}$ which is a boundary in $\cx_{\di'}$
for $\di'<\di$,
we have that $\cyc$ becomes a boundary in $\cx_\di$.
The fact that $\cyc$ is born in $\cx_{\bi}$
implies that $\fsx{\bi}$ is a positive $\dm$-simplex.
Then,
in the iteration that processes $\fsx{\bi}$
in \Cref{alg:pers},
we could let $\cyc_\bi=\cyc$ in Line~\ref{ln:find-pos-cyc} 
of the algorithm.
We show that $\fsx{\bi}$ cannot not be paired with a $(\dm+1)$-simplex $\fsx{\di'}$
for $\bi<\di'<\di$.
Suppose that the opposite it true.
Then,
in the iteration that processes $\fsx{\di'}$,
we have
$\sum_{j=1}^{k}[\cyc_{\iG_j}]=[\del(\fsx{\di'})]$.
Since $\bi=\max\{\iG_1,\ldots,\iG_k\}$,
the $\dm$-cycle
$\bar{\cyc}=\sum_{j=1}^{k}\cyc_{\iG_j}$ is born in $\cx_\bi$.
Then, $\bar{\cyc}$ is a $\dm$-cycle born in $\cx_\bi$
which is a boundary in $\cx_{\di'}$ for $\di'<\di$.
This is a contradiction.
We then have that $\fsx{\bi}$ is not paired 
in the iteration that processes $\fsx{\di}$.
Since $\cyc_\bi=\cyc$ becomes a boundary in $\cx_\di$,
$\fsx{\bi}$ must then be paired with $\fsx{\di}$.
\end{proof}

\section{Remaining details of the proof of \Cref{thm:OPBCP-np-gen}}
\label{sec:remain-pf-thm-OPBCP-np-gen}

The following is a property of the suspension operator
from~\cite{dey2020computing}
helpful for our proof.

\begin{proposition}[\hspace{0.00001pt}\cite{dey2020computing}]
\label{prop:isomorph-sus}
For any simplicial complex $\acx$
and $q\geq 1$, the following diagram commutes
\[
\begin{tikzcd}[column sep=large, row sep=large]
\Chn_q(\acx)
    \arrow[r, "\partial"]
    \arrow[d, "\sspn"]
&
\Chn_{q-1}(\acx)
    \arrow[d, "\sspn"]
\\
\Chn_{q+1}(\sspn\acx)
    \arrow[r, "\partial"]
&
\Chn_{q}(\sspn\acx)
\end{tikzcd}
\]
\end{proposition}

We have the following fact regarding the above construction.

\begin{proposition}\label{np-gen-construction-contains-pair}
$\Pers_{\dm}(\hat{\ft})$
contains a pair $\pair[\sfsx]{3\bi+2}{3\di+2}$.
\end{proposition}
\begin{proof}
Let $\chn$ be a persistent bounded $\dm$-chain
for $\pair{\bi}{\di}\in\Pers_{\dm-1}(\ft)$.
We have $\fsx{\bi}\in\del(\chn)\subseteq\cx_\bi$
and $\fsx{\di}\in\chn\subseteq\cx_\di$.
By the construction, 
we have 
$\sfsx_{3\bi+2}\in\sspn\del(\chn)\subseteq\hat{\cx}_{3\bi+2}$
and $\sfsx_{3\di+2}\in\sspn\chn\subseteq\hat{\cx}_{3\di+2}$.
By \Cref{prop:isomorph-sus},
$\del(\sspn\chn)=\sspn\del(\chn)$.
Then, $\del(\sspn\chn)$ is a $\dm$-cycle
born in $\hat{\cx}_{3\bi+2}$
which is a boundary  in $\hat{\cx}_{3\di+2}$.
By \Cref{prop:pair-iff},
we only need to show that in the filtration $\hat{\ft}$,
there does not exist a $\dm$-cycle $\cyc$ born in $\hat{\cx}_{3\bi+2}$ 
which is a boundary in $\hat{\cx}_{\di'}$
for $\di'<3\di+2$.
For contradiction, suppose there is such a $\dm$-cycle $\cyc$.
Let $\cyc=\del(\chn)$ for $\chn\subseteq\hat{\cx}_{\di'}$.
Let $\chn'$ be the $(\dm+1)$-chain
consisting of simplices in $\chn$ inserted after $\sfsx_{3\bi+2}$ in $\hat{\ft}$.
By arguments  in the proof of \Cref{prop:pv-pbc-same},
$\del(\chn')$ is born in $\hat{\cx}_{3\bi+2}$.
Since the maximum dimension of simplices in $\ft$ is $\dm$,
the $(\dm+1)$-simplices in $\chn'$ must be cones of the form $\oG_i\cdot\fsx{j}$
for $i=1,2$ and $\bi< j\leq\di$.
Then, for any cone $\oG_1\cdot\fsx{j}\in\chn'$,
the cone $\oG_2\cdot\fsx{j}$ must also be in $\chn'$
(and vice versa).
The reason is that if this is not true,
$\fsx{j}\in\del(\oG_1\cdot\fsx{j})$ must be in $\del(\chn')$
because there are no other simplices in $\chn'$ whose boundaries
contain $\fsx{j}$.
Since $\fsx{j}$ is inserted after $\sfsx_{3\bi+2}$ in $\hat{\ft}$,
we have $\del(\chn')\not\subseteq\hat{\cx}_{3\bi+2}$, 
contradicting the fact that $\del(\chn')$ is born in $\hat{\cx}_{3\bi+2}$.
Now,
since for any $\oG_1\cdot\fsx{j}\in\chn'$,
$\oG_2\cdot\fsx{j}$ is also in $\chn'$
(and vice versa),
we have $\chn'\in\sspn(\Chn_{\dm}(\cx))$.
Since $\sspn$ is injective, 
let $\sspn^{-1}\chn'$ denote 
the inverse image of $\chn'$. 
We have $\sspn^{-1}\chn'\subseteq{\cx}_{\di''}$
for $\di''<\di$
because $\hat{\cx}_{3\di+2}=\sspn\cx_{\di}$
and $\chn'\subseteq\hat{\cx}_{\di'}$
for $\di'<3\di+2$.
By \Cref{prop:isomorph-sus}, we have
\[
\begin{tikzcd}[column sep=large, row sep=large]
\sspn^{-1}\chn'
    \arrow[r, maps to,  "\partial"]
    \arrow[d, maps to, "\sspn"]
&
\del(\sspn^{-1}\chn')
    \arrow[d, maps to, "\sspn"]
\\
\chn'
    \arrow[r, maps to, "\partial"]
&
\del(\chn')
\end{tikzcd}
\]
Hence, $\del(\sspn^{-1}\chn')=\sspn^{-1}\del(\chn')$.
Since $\del(\chn')$ is born in $\hat{\cx}_{3\bi+2}$,
we have that $\del(\sspn^{-1}\chn')$ is born in $\cx_\bi$.
Then,
$\del(\sspn^{-1}\chn')$ is a cycle born in $\cx_\bi$
which is a boundary in ${\cx}_{\di''}$
for $\di''<\di$. 
By \Cref{prop:pair-iff},
this is contradicts
the fact that
$\pair{\bi}{\di}\in\Pers_{\dm-1}(\ft)$.
\end{proof}

We now provide the proof of \Cref{thm:OPBCP-np-gen}.

\begin{proof}[Proof of \Cref{thm:OPBCP-np-gen}]
We show that 
a minimum persistent bounded $(\dm+1)$-chain $\chn$ for $\pair[\sfsx]{3\bi+2}{3\di+2}
\in\Pers_{\dm}(\hat{\ft})$ provides 
a minimum persistent bounded $\dm$-chain for $\pair{\bi}{\di}
\in\Pers_{\dm-1}({\ft})$.
Let $\chn'$ be the $(\dm+1)$-chain
consisting of simplices in $\chn$ inserted after $\sfsx_{3\bi+2}$ in $\hat{\ft}$.
By arguments similar to those in the proof of \Cref{prop:pv-pbc-same},
we have that $\chn'$ is also a minimum 
persistent bounded $(\dm+1)$-chain for $\pair[\sfsx]{3\bi+2}{3\di+2}$.
We show that $\sspn^{-1}\chn'$ is 
a minimum persistent bounded $\dm$-chain for $\pair{\bi}{\di}$.
For contradiction,
suppose that 
there is a persistent bounded $\dm$-chain $\chnx$ for $\pair{\bi}{\di}$
with $\wt(\chnx)<\wt(\sspn^{-1}\chn')$.
Then, $\sspn\chnx$ is a persistent bounded $(\dm+1)$-chain for $\pair[\sfsx]{3\bi+2}{3\di+2}$
with $\wt(\sspn\chnx)=\wt(\chnx)<\wt(\sspn^{-1}\chn')=\wt(\chn')$,
contradicting the fact that
$\chn'$ is a minimum 
persistent bounded $(\dm+1)$-chain for $\pair[\sfsx]{3\bi+2}{3\di+2}$.
\end{proof} 

\end{document}